\documentclass[prd, aps, 10pt, twocolumn, nofootinbib, superscriptaddress, preprintnumbers, balancelastpage, longbibliography, reprint]{revtex4-2}

\usepackage{silence}
\usepackage[english]{babel}

\usepackage{amsmath, mathtools, physics, graphicx, subfigure, multirow, tabularx, booktabs, slashed, bm, graphics, hyperref, aas_macros, color, xcolor, newtxtext, comment, quantikz}
\usepackage[utf8]{inputenc}
\usepackage{siunitx}
\usepackage[capitalise,nameinlink]{cleveref}
\crefname{section}{Sec.}{Secs.}
\crefname{subsection}{Sec.}{Secs.}
\crefname{subsubsection}{Sec.}{Secs.}
\Crefname{section}{Section}{Sections}
\ExplSyntaxOn
\msg_redirect_name:nnn { siunitx } { physics-pkg } { none }
\ExplSyntaxOff

\hypersetup{
     colorlinks = true,
     linkcolor={blue!100!black},
     citecolor={blue!100!black},
     urlcolor={blue!100!black}
}

\newcommand{\Psig}{P_\text{sig}}
\newcommand{\Nsig}{N_\text{sig}}
\newcommand{\Pbkg}{P_\text{bkg}}
\newcommand{\Ptot}{P_\text{tot}}

\newcommand{\Ntry}{N_\text{try}}
\newcommand{\Nrep}{N_\text{rep}}
\newcommand{\Tbin}{T_\text{bin}}
\newcommand{\nbin}{n_\text{bin}}
\newcommand{\SR}{\text{SR}}
\newcommand{\DM}{\text{DM}}

\newcommand{\zeq}{z_\text{eq}}
\newcommand{\ext}{\text{ext}}

\newcommand{\peff}{p_\text{eff}}
\newcommand{\GHZ}{\text{GHZ}}

\begin{document}

\preprint{MIT--CTP/6176}

\title{Fluxonium qubits as tunable quantum sensors for dark photon dark matter}

\author{So Chigusa}
\thanks{\href{mailto:schigusa@mit.edu}{schigusa@mit.edu}, \href{https://orcid.org/0000-0001-6005-4447}{0000-0001-6005-4447}}
\affiliation{Center for Theoretical Physics -- a Leinweber Institute, Massachusetts Institute of Technology, Cambridge, MA 02139, USA}

\author{Marianne Moore}
\thanks{\href{mailto:mariannemoore@uchicago.edu}{mariannemoore@uchicago.edu}, \href{https://orcid.org/0000-0002-6424-0594}{0000-0002-6424-0594}}
\affiliation{Center for Theoretical Physics -- a Leinweber Institute, Massachusetts Institute of Technology, Cambridge, MA 02139, USA}
\affiliation{Kavli Institute for Cosmological Physics, University of Chicago, Chicago, IL 60637, USA}
\affiliation{Fermi National Accelerator Laboratory, Batavia, IL 60510, USA}

\author{Neill C. Warrington}
\thanks{\href{mailto:neill.warrington@ll.mit.edu}{neill.warrington@ll.mit.edu}, \href{https://orcid.org/0009-0004-1834-7421}{0009-0004-1834-7421}}
\affiliation{Center for Theoretical Physics -- a Leinweber Institute, Massachusetts Institute of Technology, Cambridge, MA 02139, USA}
\affiliation{MIT Lincoln Laboratory, Lexington, MA 02421, USA}

\date{\today}

\begin{abstract}
    We propose fluxonium qubits as tunable quantum sensors for dark photon dark matter, which would behave as a weak electric field oscillating at a frequency set by its unknown mass.
    While resonant searches reach small couplings for a narrow band and broadband searches cover wide ranges with less sensitivity, a tunable qubit can be both: it detects the field resonantly and its transition frequency can be tuned in situ over a wide frequency band.
    Fluxonium qubits are particularly interesting; their transition frequency can cover about 2 MHz to 10 GHz across designs, and their coherence times can exceed a millisecond at the half-flux sweet spot.
    Using a realistic noise model including Markovian relaxation and dephasing, thermal excitation, and gate and readout errors, we derive the signal and background probabilities to second order in a weak transverse drive, and the optimal interrogation time, for any two-level sensor.
    Then, we evaluate the reach of over 200 fluxonium qubits with measured circuit parameters and rank the devices by the area of parameter space they newly probe, a metric that also compares them with published searches.
    We show that 100 qubits of the best fluxonium design, operated for one year, can probe kinetic mixing down to $\epsilon\simeq(2\text{--}4)\times10^{-12}$ over 1.5--11 GHz, below existing limits over more than half of this band, in the gaps between the narrow bands already probed by resonant searches, and that a GHZ state with the same number of qubits does not always improve the sensitivity.
    With transition frequencies in the megahertz range, heavy fluxonium designs extend the frequency coverage below that of most resonant searches and other quantum sensors and, in an enclosure that does not screen the field, could probe 20--30 MHz below the robust laboratory and astrophysical limits.
    
\end{abstract}

\maketitle

\section{Introduction}

Dark photons are massive vector bosons that can interact with the electromagnetic current through kinetic mixing with ordinary photons, providing a simple connection between a dark sector and the Standard Model~\cite{Holdom:1985ag, Caputo:2021eaa}.
For masses below about \SI{10}{\electronvolt}, their number density is so large that they would behave as a classical field, coherent over about $10^6$ periods~\cite{Hui:2021tkt}.
Dark photon dark matter would therefore appear in a detector as a weak, narrowband effective electric field oscillating at a frequency set by the unknown dark photon mass, motivating searches with sensitive electromagnetic detectors that can scan across frequencies.

Existing searches make use of various classical and quantum technologies to constrain dark photons.
Because their mass is unknown, experiments can trade depth in coupling strength against coverage in frequency.
Resonant searches build up the field in a high-quality cavity and reach small couplings, but only within a narrow bandwidth around the resonance, so that each mass would need a separate resonator~\cite{Schneemann:2023bqc, Cervantes:2022gtv, SHANHE:2023kxz}.
Broadband searches instead collect the radiation emitted by a conducting surface or use antennas~\cite{Horns:2012jf, BREAD:2023xhc, DOSUE-RR:2023yml, Levine:2024noa, An:2022hhb}.
Proposed plasma haloscopes and lumped-element resonators extend the two approaches to higher and lower masses~\cite{ALPHA:2022rxj, Chaudhuri:2014dla, Silva-Feaver:2016qhh}.
Quantum techniques already let such searches beat the standard quantum limit of linear amplification, for example by lowering the noise with squeezed states~\cite{Malnou:2018dxn} or Schr\"odinger cat states~\cite{Zheng:2025qgv}, or by counting photons with superconducting qubits~\cite{Dixit:2020ymh}, so far at a fixed frequency.
What remains difficult is to combine wide frequency coverage with single-quantum sensitivity, without a separately tuned resonator for every mass.

Qubits are natural detectors of weak oscillating fields: driven on resonance, they build up an excitation probability that grows quadratically in time until relaxation, dephasing, and thermal excitation dominate~\cite{Degen:2016pxo}.
Read out in its energy basis, a qubit counts single excitations, so its background comes from thermal excitation and readout errors rather than from the quantum noise of linear amplification.
A tunable qubit can combine the depth of resonant searches with the coverage of broadband ones: it detects the field resonantly, while its transition frequency can be tuned in situ by an external magnetic flux over a wide frequency band.
There is growing interest in using qubits as quantum sensors for dark matter searches~\cite{Moroi:2026ges}.
In superconducting qubits, the electric field from dark photons could resonantly drive the transition between the ground and first excited states, and repeated preparation and readout would reveal an excess excitation probability~\cite{Chen:2022quj}.
Widely tunable transmons could target approximately \SIrange{1}{10}{\giga\hertz}, or dark photon masses of \SIrange{4}{40}{\micro\electronvolt}~\cite{Chen:2022quj}.
A search with three tunable transmons near \SI{4}{\giga\hertz}, each covering about \SI{5}{\mega\hertz}, has been performed~\cite{Kang:2025kaf}.
Entangling qubits can enhance the signal response by coherently combining their evolution under the dark matter field~\cite{Chen:2023swh, Sichanugrist:2024wfk}.

Here, we propose to detect dark photons with superconducting fluxonium qubits~\cite{Manucharyan_2009}.
Across circuit designs and flux biases, fluxonium transition frequencies range from about \SI{2}{\mega\hertz} to \SI{10}{\giga\hertz}~\cite{Nguyen:2018den, Najera-Santos:2023jnp}, and a single device can be tuned over a decade or more, which opens masses below those usually considered with transmon sensors.
Furthermore, these qubits frequently reach coherence times above \SI{1}{\milli\second} at the half-flux sweet spot and exhibit fast, high-fidelity single- and two-qubit gates~\cite{Somoroff:2023mzx, Wang:2024wjs}, the latter needed to prepare entangled states.
Whereas the weak anharmonicity of transmon circuits can lead to leakage errors outside the computational subspace, fluxonium qubits near the half-flux sweet spot have a large gap between the ${\ket{0} \to \ket{1}}$ and ${\ket{1} \to \ket{2}}$ transitions, allowing for fast control without leakage~\cite{Rower:2024rlc}.
Moreover, their additional inductive energy permits distinct light and heavy fluxonium regimes with different spectra and matrix elements~\cite{Earnest:2018rby, Chapple:2026lsj}.

In quantum metrology, noise limits the gain of quantum sensors over classical ones and the benefit of entangling them~\cite{Huelga:1997mw, Demkowicz-Dobrzanski:2012dnq}.
Whether a qubit search is competitive, and whether entangling qubits improves it, depend on relaxation, dephasing, thermal excitation, and the errors of gates and readout, which together also set how long each measurement should last.
To answer these questions, we derive the signal and background probabilities to second order in a weak transverse drive, and the optimal interrogation time, for any two-level sensor with Markovian relaxation and dephasing, including readout and gate errors.
We treat uncorrelated qubits with transition frequencies far above or far below the thermal scale ${k_BT_{\rm phys}/h\approx\SI{0.21}{\giga\hertz}}$ at ${T_{\rm phys}=\SI{10}{\milli\kelvin}}$, and GHZ states of ${n_q\gg1}$ qubits read out by parity through their leading collective response.
Far above the thermal scale, the optimal interrogation time remains of order $T_1$ even when ${T_2\ll T_1}$; far below it, in the same limit, the optimum approaches $\sqrt{2T_1T_2}$ when readout errors are small.
At current gate and readout error rates, the GHZ scan rate never reaches the $n_q^4$ scaling that holds when readout errors dominate the background~\cite{Bodas:2025vff}, stops improving at a few hundred qubits, and exceeds that of the same number of uncorrelated qubits mainly when the dark matter coherence time is not much longer than the coherence time of the GHZ state.

Using a realistic noise model, we evaluate the reach of over 200 fluxonium qubits with measured circuit parameters~\cite{FluxoniumGithub, fluxoniumdb}.
We rank the devices by the area of parameter space they newly probe, a metric adapted from Refs.~\cite{Chaudhuri:2018rqn, Chaudhuri:2019ntz} that also compares them with published searches, each against the limits that preceded it.
We show that 100 qubits of the best fluxonium design, operated for one year, can probe kinetic mixing down to ${\epsilon\simeq(2\text{--}4)\times10^{-12}}$ over \SIrange{1.5}{11}{\giga\hertz}, below existing limits over more than half of this band, in the gaps between the narrow bands already probed by resonant searches.
At equal exposure, this design covers more new parameter space than any haloscope search since 2016 and any search above \SI{1}{\giga\hertz}.
With transition frequencies in the megahertz range, heavy fluxonium designs extend the frequency coverage below that of most resonant searches and other quantum sensors.
If its enclosure does not screen the field, a heavy fluxonium operated as 100 qubits in a GHZ state would probe \SIrange{20}{30}{\mega\hertz}, far below the thermal scale, down to ${\epsilon\approx4\times10^{-12}}$, below the robust laboratory and astrophysical limits and comparable to the contested limits from spectral distortions of the cosmic microwave background.
With the \SI{5}{\centi\metre} cavity considered here, screening suppresses the field at these frequencies so strongly that the search is not competitive.

This paper is organized as follows.
In \cref{sec:fluxonium}, we introduce fluxonium qubits and a realistic treatment of their environmental noise, including the general open-system description used in the following sections.
\Cref{sec:DP_DM} presents how dark matter can generally affect superconducting qubit architectures; the discussion is not restricted to fluxonium qubits.
In \cref{sec:measurement}, we derive the signal response, background, and optimal interrogation time for the uncorrelated and GHZ protocols, independently of the qubit platform and of the origin of the weak signal.
\Cref{sec:sensitivity} applies these results to fluxonium qubits, introduces the discovery area, and compares the scan rates of uncorrelated and entangled qubits.
Finally, we summarize in \cref{sec:summary}.

\section{\label{sec:fluxonium}Fluxonium qubits}

The response of a fluxonium qubit to noise or a weak external field is determined by its transition frequency, the relevant transition matrix elements, and its relaxation and coherence times.
We first introduce the isolated circuit and its two-level description, then use a Lindblad master equation to identify the timescales that govern its evolution in the presence of environmental noise.
Finally, we specify the noise rates used for fluxonium.
We use ${\hbar=c=1}$ throughout.

\subsection{\label{sec:Hamiltonian}Isolated fluxonium}

The isolated fluxonium Hamiltonian is given by
\begin{align}\label{eq:fluxonium_Hamiltonian}
    \hat{\mathcal{H}}_f &= 4 E_C \hat{n}^2 + \frac{1}{2} E_L \hat{\phi}^2 - E_J \cos \big( \hat{\phi} - \phi_\ext \big) ,
\end{align}
where the dimensionless flux and charge operators obey the commutation relation ${[\hat{\phi},\hat{n}]=i}$.
The parameters $E_C$, $E_J$, and $E_L$ are the capacitor charging energy, the Josephson energy of the small junction, and the inductive energy of the Josephson junction array, respectively.
The Hamiltonian is characterized by a harmonic trap due to the $E_L$ term, and a flux-tuned periodic potential through the $E_J$ term. 
The external flux is parametrized by ${\phi_\ext/(2\pi)\equiv\Phi_\ext/\Phi_0}$, where $\Phi_0$ is the superconducting flux quantum.
Typical values of the Hamiltonian parameters are ${E_L/h\sim\SI{0.1}{\giga\hertz}}$, ${E_J/h\sim\SI{5}{\giga\hertz}}$, and ${E_C/h\sim\SI{2}{\giga\hertz}}$~\cite{fluxoniumdb, FluxoniumGithub}, where $h$ is Planck's constant.

\begin{figure*}[ttt]
    \includegraphics[width=\linewidth]{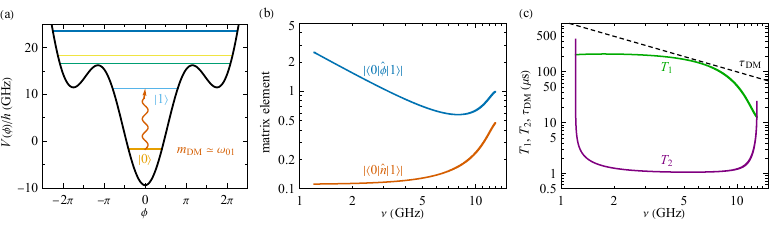}
    \caption{
    (a) Potential and eigenvalues at zero external flux for a light fluxonium qubit with $E_J/h = \SI{9.4}{\giga\hertz}$, $E_C/h = \SI{3.4}{\giga\hertz}$, and $E_L/h = \SI{1.2}{\giga\hertz}$, corresponding to the realization from Ref.~\cite{Kou:2016spm}.
    The effect of dark matter resonant with the qubit transition is also illustrated.
    (b) Charge and flux matrix elements $\abs*{\!\mel{1}{\hat{n}}{0}}, \abs*{\!\mel{1}{\hat{\phi}}{0}}$ as functions of the transition frequency, obtained with \texttt{scqubits} by varying the external flux.
    (c) Relaxation ($T_1$) and decoherence ($T_2$) timescales of the fluxonium qubit, computed with \crefrange{eq:total_relaxation}{eq:G_dephasing}.
    In this frequency range, the dark matter coherence time $\tau_\DM$ (\cref{eq:tauDM}) sits above $T_1$ and $T_2$.}
    \label{fig:potential_times_mels}
\end{figure*}

To lowest order near the central minimum, tuning the external flux to zero gives a harmonic oscillator potential with additional wells at higher energies, as shown in \cref{fig:potential_times_mels}(a).
At ${\phi_\ext/(2\pi)=0.5}$, also called half flux, the potential instead has two degenerate lowest minima.
In the regime where tunneling between these wells is weak, the ground and first excited states form a closely spaced doublet, separated from higher excited states.
Varying the circuit parameters also gives access to qualitatively different regimes, termed ``light'' and ``heavy'' fluxonium.
For example, heavy fluxonium has ${E_J \gg E_C}$ and shows weak tunneling between neighboring wells, while the external flux controls the relative energies of these wells~\cite{Earnest:2018rby, Najera-Santos:2023jnp}.
In contrast, light fluxonium has ${E_J \approx E_C}$~\cite{An:2023}. 
At half flux, the energy levels above the first excited state are close to those of a harmonic potential.
The charge matrix elements $\mel{i}{\hat{n}}{j}$ of light fluxonium are largest between nearby levels, with $\abs{i-j}$ small but nonzero, forming bands near the diagonal~\cite{Chapple:2026lsj}.
Heavy fluxonium lacks this band structure: its charge matrix elements are generically smaller, and more of them are nonzero.

We focus on the ground $\ket{0}$ and first excited state $\ket{1}$ for each of the qubits (also represented as $\ket{g}$ and $\ket{e}$, respectively).
The transition angular frequency is ${\omega_0=E_1-E_0}$, and the corresponding frequency is ${\nu=\omega_0/(2\pi)}$.
The transition frequency is tunable between its values at half flux and at zero flux.
Combined over the designs compiled in Refs.~\cite{fluxoniumdb, FluxoniumGithub}, these tuning ranges cover about \SIrange{0.3}{10}{\giga\hertz} for light fluxonium and about \SI{2}{\mega\hertz} to \SI{3}{\giga\hertz} for heavy fluxonium.

The transition frequency determines the resonance condition, while matrix elements of the operators coupled to a perturbation determine the strength of the resulting transitions.
For fluxonium, the charge and flux matrix elements enter both the environmental relaxation rates and the dark photon coupling, described in \cref{sec:open_system} and \cref{sec:DP_DM}, respectively.
We calculate the eigenenergies $E_0,E_1$ and flux matrix element $\langle 1\vert\hat{\phi}\vert 0\rangle$ for each value of $\phi_\ext$ using the \texttt{scqubits} package~\cite{Chitta:2022hvr, Groszkowski:2021jjo}, which numerically diagonalizes the Hamiltonian for each choice of parameters $\lbrace E_J, E_C, E_L \rbrace$.
The commutator ${[\hat{\mathcal{H}}_f,\hat{\phi}]=-8iE_C\hat{n}}$ relates the magnitudes of the charge and flux matrix elements,
\begin{align}\label{eq:charge_flux_matrix_elements}
    \abs*{\!\mel{1}{\hat{n}}{0}} &= \frac{\omega_0}{8E_C}\abs*{\!\mel{1}{\hat{\phi}}{0}} .
\end{align}
The charge matrix element $\mel{1}{\hat{n}}{0}$ gives the amplitude of a photon-induced transition and is roughly constant as a function of frequency or external flux, except close to zero flux~\cite{Zhu:2013box}, as shown in \cref{fig:potential_times_mels}(b).
Its value tends to be slightly smaller than unity for light fluxonium, while for heavy fluxonium, it can be as small as ${\sim 10^{-3}}$.
In heavy fluxonium, the flux matrix element between states localized in different wells can be exponentially suppressed, whereas at half flux the symmetric and antisymmetric superpositions can reach ${\abs*{\!\mel{1}{\hat\phi}{0}}\sim\pi}$~\cite{Najera-Santos:2023jnp}.

For a perfect harmonic oscillator, an operator linear in the oscillator coordinates connects the ground state only to the first excited state.
The fluxonium Hamiltonian is anharmonic, and its eigenstates generally differ from oscillator Fock states.
At the symmetric points ${\phi_\ext/(2\pi)\in\{0,0.5\}}$, the Hamiltonian has parity symmetry, while $\hat{n}$ and $\hat{\phi}$ are odd under parity.
Consequently, only odd-parity excited states can be reached from the even-parity ground state through these operators; in particular, ${\mel{2}{\hat{n}}{0}=0}$.
Away from these points, parity no longer imposes this selection rule.
Together with the energy separations, these matrix elements determine whether higher levels can be neglected.
For a light fluxonium, the matrix element $\mel{1}{\hat{n}}{0}$ remains about an order of magnitude larger than for higher transitions from the ground state, so higher levels add little sensitivity.
For a heavy fluxonium, the hierarchy is reversed: $\mel{1}{\hat{n}}{0}$ is strongly suppressed, while transitions to higher levels at somewhat larger frequencies have matrix elements of order unity.

In the ordered basis $(\ket{1},\ket{0})$, we use the single-particle Pauli operators
\begin{align*}
    \hat{\sigma}_x &= \dyad{1}{0}+\dyad{0}{1} , \\
    \hat{\sigma}_y &= -i\dyad{1}{0}+i\dyad{0}{1} , \\
    \hat{\sigma}_z &= \dyad{1}-\dyad{0} .
\end{align*}
The raising and lowering operators are ${\hat{\sigma}_\pm=(\hat{\sigma}_x\pm i\hat{\sigma}_y)/2}$, so that ${\hat{\sigma}_+=\dyad{1}{0}}$ and ${\hat{\sigma}_-=\dyad{0}{1}}$.
After removing an overall energy shift, the Hamiltonian generating time evolution in this subspace is ${\hat{\mathcal{H}}_0=(\omega_0/2)\hat{\sigma}_z}$.
The two-level description assumes that transitions to higher states remain negligible over the sensing interval.

\subsection{\label{sec:open_system}Open-system dynamics}

Fluxonium qubits are operated in cold environments to suppress thermal excitation, but relaxation and dephasing still limit the useful sensing time.
We describe these effects with constant rates in a Markovian master equation.
In the interaction picture with respect to $\hat{\mathcal{H}}_0$, the single-qubit density matrix $\rho_I$ obeys
\begin{align}\label{eq:lindblad_qubit}
    \dv{\rho_I}{t} &= -i[\hat{\mathcal{H}}_I,\rho_I] \nonumber \\
    &\quad + \sum_{i=\uparrow,\downarrow,\phi}\Gamma_i\left(
    \hat{L}_i\rho_I\hat{L}_i^\dagger
    -\frac{1}{2}\left\lbrace\hat{L}_i^\dagger\hat{L}_i,\rho_I\right\rbrace
    \right) .
\end{align}
Here $\hat{\mathcal{H}}_I$ is an external perturbation written in this interaction picture; for the dark matter signal, it is derived in \cref{sec:DP_drive}, and it vanishes in the absence of a signal.
The Lindblad jump operators are ${\hat{L}_\uparrow=\hat{\sigma}_+}$, ${\hat{L}_\downarrow=\hat{\sigma}_-}$, and ${\hat{L}_\phi=\hat{\sigma}_z/\sqrt{2}}$, associated with excitation, relaxation, and pure dephasing, respectively.

The density matrix can be parametrized in terms of Pauli matrices,
\begin{align}\label{eq:density_matrix}
    \rho_I(t) &= \frac{1}{2}\left(\bm{1}+x(t)\hat{\sigma}_x+y(t)\hat{\sigma}_y+z(t)\hat{\sigma}_z\right) .
\end{align}
The ground population is ${[1-z(t)]/2}$, and the excited population is ${[1+z(t)]/2}$.
In the absence of a signal, substituting the density matrix parametrization into \cref{eq:lindblad_qubit} gives
\begin{align}\label{eq:bloch_noise_rates}
    \dot{x} &= -\left(\frac{\Gamma_\uparrow+\Gamma_\downarrow}{2}+\Gamma_\phi\right)x , \nonumber \\
    \dot{y} &= -\left(\frac{\Gamma_\uparrow+\Gamma_\downarrow}{2}+\Gamma_\phi\right)y , \nonumber \\
    \dot{z} &= -(\Gamma_\uparrow+\Gamma_\downarrow)z+\Gamma_\uparrow-\Gamma_\downarrow .
\end{align}
Thus, ${\hat{\mathcal{H}}_I = 0}$ leads all components of the density matrix to evolve independently.
Solving these equations yields
\begin{align}
    x(t) &= x(0)e^{-t/T_2} , \nonumber\\
    y(t) &= y(0)e^{-t/T_2} ,\nonumber \\
    z(t) &= \zeq+[z(0)-\zeq]e^{-t/T_1} , \label{eq:bloch_noise_solution}
\end{align}
where the thermal population difference is $\zeq\equiv(\Gamma_\uparrow-\Gamma_\downarrow)/(\Gamma_\uparrow+\Gamma_\downarrow)$ and the decay rates are
\begin{align}\label{eq:T1_T2_rates}
    \frac{1}{T_1} &= \Gamma_\uparrow+\Gamma_\downarrow \equiv \Gamma_1 , \\
    \frac{1}{T_2} &= \frac{1}{2T_1}+\Gamma_\phi
    =\frac{1}{2T_1}+\frac{1}{T_\phi} . \label{eq:T2_dephasing}
\end{align}
Thus, $T_1$ describes relaxation of the population towards equilibrium, and $T_2$ describes decoherence.
The pure dephasing rate is ${\Gamma_\phi=T_\phi^{-1}}$ with this jump-operator normalization, and ${T_2\leq 2T_1}$.
Here $T_2$ denotes the transverse coherence time in our Markovian model.\footnote{
    Experimentally, Ramsey measurements give the free evolution coherence time $T_2^\ast$, while Hahn echo measurements give $T_{2E}$; other dynamical decoupling sequences have their own coherence times~\cite{Somoroff:2023mzx}.
    The protocol dependence is sourced from refocusing of correlated noise, which is not captured by the Markovian model with constant rates considered here.
}
The relation between decay rates in \cref{eq:T2_dephasing} assumes exponential decay envelopes and does not generally relate the measured decay times when dephasing is nonexponential.

For an environment at physical temperature $T_{\rm phys}$, detailed balance fixes the ratio of the upward and downward rates and the thermal population difference $\zeq$, 
\begin{align}
    \frac{\Gamma_\uparrow}{\Gamma_\downarrow} &= e^{-\omega_0/(k_B T_{\rm phys})} , \\
    \zeq &= -\tanh\left(\frac{\omega_0}{2k_B T_{\rm phys}}\right) .
\end{align}
This polarization approaches $-1$ for ${\omega_0\gg k_B T_{\rm phys}}$ and $0$ for ${\omega_0\ll k_B T_{\rm phys}}$.
Fluxonium qubits are operated in dilution refrigerators with base temperatures of ${\sim \SIrange{10}{20}{\milli\kelvin}}$~\cite{Rower:2024rlc, Mencia:2024nyy}, and an effective qubit temperature of \SI{20}{\milli\kelvin} has been reported~\cite{Nie:2024jfk}.
We use ${T_{\rm phys}=\SI{10}{\milli\kelvin}}$ in our numerical results.
For a qubit initialized in the ground state, $z(0)=-1$, \cref{eq:bloch_noise_solution} gives the probability of a thermal excitation during the sensing interval $t$,
\begin{align}\label{eq:thermal_background}
    \Pbkg(t) &= \frac{1-e^{-t/T_1}}{1+e^{\omega_0/(k_B T_{\rm phys})}} .
\end{align}
This probability supplies the thermal contribution to dark counts in the measurement protocol. 

\subsection{\label{sec:noise}Relaxation and dephasing in fluxonium}

We now specify the rates entering the open-system description for fluxonium.
We model the relaxation rate due to the two dominant loss mechanisms for any external flux, dielectric loss and $1/f$ flux noise contributions~\cite{Ateshian:2025bbt},
\begin{align}\label{eq:total_relaxation}
    \Gamma_1 &= \Gamma_1^\text{diel}+\Gamma_1^{1/f} .
\end{align}
Other noise sources exist in fluxonium, but are subdominant.
The rates are approximately~\cite{Nguyen:2018den, Zhang:2023tku}
\begin{align}\label{eq:G_diel}
    \Gamma_1^\text{diel} &= \frac{\omega_0^2}{8E_C}\abs*{\!\mel{1}{\hat{\phi}}{0}}^2
    \coth\left(\frac{\omega_0}{2k_B T_{\rm phys}}\right)\frac{1}{Q} , \\
    \Gamma_1^{1/f} &= 8\pi^3 E_L^2\abs*{\!\mel{1}{\hat{\phi}}{0}}^2\frac{(A_L/\Phi_0)^2}{\omega_0} \nonumber \\
    &\quad\times\left(1+e^{-\omega_0/(k_B T_{\rm phys})}\right) . \label{eq:G_flux}
\end{align}
Here $Q=[2\tan\delta_C(\omega_0)]^{-1}$ parametrizes dielectric loss in our normalization.
$A_L$ is the amplitude of the flux noise.
We use ${Q\simeq5\times10^5}$ as a benchmark, corresponding to ${\tan\delta_C\simeq10^{-6}}$ close to the measured value in Ref.~\cite{Sun:2023zar}.
For the flux noise amplitude, we take ${A_L/\Phi_0\simeq5\times10^{-6}}$, comparable to the one inferred from Hahn echo measurements in Ref.~\cite{Somoroff:2023mzx}.
The thermal factors in these rates include both excitation and relaxation; the individual rates are recovered from \cref{eq:T1_T2_rates} as ${\Gamma_\downarrow=\Gamma_1/(1+e^{-\omega_0/(k_B T_{\rm phys})})}$ and ${\Gamma_\uparrow=\Gamma_1-\Gamma_\downarrow}$.

Low-frequency flux fluctuations also change the transition frequency and cause pure dephasing.
For the effective dephasing rate used in our Markovian description, we use the estimate~\cite{Nguyen:2018den}
\begin{align}\label{eq:G_dephasing}
    \Gamma_\phi &= 2\pi\sqrt{\ln 2}\frac{A_L}{\Phi_0}\abs{\dv{\omega_0}{\phi_\ext}} .
\end{align}
We adopt this echo-derived dephasing scale as a phenomenological benchmark in our exponential model.\footnote{
    \Cref{eq:G_dephasing} is the Gaussian decay rate of the Hahn echo signal under $1/f$ flux noise~\cite{Somoroff:2023mzx}.
    For simplicity, the protocols in \cref{sec:measurement_protocols} use free evolution; this generally makes dephasing away from the symmetry point faster.
    Therefore, our estimate of $T_2$ away from the symmetry points is somewhat optimistic.
    It is also possible to refocus low-frequency noise by a train of $\pi$ pulses, which is beyond scope here.
}
Away from zero and half flux, pure dephasing can dominate, giving ${T_1\gg T_2\simeq T_\phi}$.
At these symmetry points, the first derivative of the transition frequency vanishes, suppressing the contribution in \cref{eq:G_dephasing} and allowing $T_2$ to approach the relaxation limit $2T_1$ within this model.
\Cref{fig:potential_times_mels}(c) presents the timescales calculated using \crefrange{eq:total_relaxation}{eq:G_dephasing} and using the matrix elements extracted from \texttt{scqubits} for a light fluxonium qubit.
The flux dependence of the transition frequency, matrix elements, and noise rates therefore determines both the resonance condition and the time available for sensing.

\section{\label{sec:DP_DM}Dark photon coupling to fluxonium qubits}

We now turn on the feeble signal we wish to study using superconducting qubits.
A coherent dark photon~(DP) field can drive resonant transitions between fluxonium states through its kinetic mixing coupling with the photon.
With dark photons constituting all of the dark matter~(DM), we first relate their density to the effective electric field they would generate through their coupling to photons, then account for an electromagnetic shield surrounding the qubit to reduce background and derive the driven two-level dynamics.

\subsection{\label{sec:DP_kinetic}Kinetic mixing and the dark matter field}

The photon and dark photon can be jointly described by the four-dimensional Lagrangian density~\cite{Caputo:2021eaa}
\begin{align}\label{eq:DP_lagrangian}
    \mathcal{L} &= -\frac{1}{4}F'_{\mu\nu}F^{\prime\mu\nu}
    -\frac{1}{4}X_{\mu\nu}X^{\mu\nu}
    +\frac{\epsilon}{2}F'_{\mu\nu}X^{\mu\nu} \nonumber \\
    &\quad +\frac{1}{2}m_\DM^2 X_\mu X^\mu
    -J_\mathrm{EM}^\mu A'_\mu .
\end{align}
Here $F'_{\mu\nu}$ and $X_{\mu\nu}$ are the field strengths of the photon $A'_\mu$ and dark photon $X_\mu$, $J_\mathrm{EM}^\mu$ is the electromagnetic current, $m_\DM$ is the dark photon mass, and ${\epsilon \ll 1}$ is the kinetic mixing parameter.
To first order in $\epsilon$, the field redefinition ${A'_\mu=A_\mu+\epsilon X_\mu}$ diagonalizes the kinetic terms, leaving the interaction Lagrangian
\begin{align}\label{eq:DP_current_coupling}
    \mathcal{L}_\mathrm{int} &= -J_\mathrm{EM}^\mu(A_\mu+\epsilon X_\mu) .
\end{align}
Ordinary charges therefore respond to the combination of the electromagnetic field and the dark photon field weighted by $\epsilon$.

For ${m_\DM\lesssim\mathcal{O}(10)\,\si{\electronvolt}}$, the dark photon occupation number is large, so the field behaves as a classical, oscillating vector wave whose energy density is given by the local dark matter density in the Galactic halo $\rho_\DM=\SI{0.45}{\giga\electronvolt\per\cubic\centi\metre}$~\cite{Caputo:2021eaa}.
The finite velocity dispersion, characterized by ${v\sim10^{-3}}$, gives the dark matter signal a spread in angular frequency of order $m_\DM v^2$ and a characteristic coherence time~\cite{Chaudhuri:2014dla, Foster:2017hbq, Cheong:2024ose}
\begin{align}\label{eq:tauDM}
    \tau_\DM &\approx \frac{2\pi}{m_\DM v^2} .
\end{align}
The field also varies spatially over a coherence length of order $(m_\DM v)^{-1}$.
For dark matter masses equivalent to frequencies below approximately \SI{10}{\giga\hertz}, the field is spatially coherent over $\mathcal{O}(10)\si{\metre}$.
For sensing intervals shorter than $\tau_\DM$ and apparatus sizes small compared with this length, we approximate the field as a spatially uniform oscillation with a constant phase,
\begin{align}\label{eq:DP_classical_field}
    \vec{X}(t) &= X_0\hat{e}\cos(m_\DM t+\alpha) , \\
    \rho_\DM &= \frac{1}{2}m_\DM^2 X_0^2 ,
\end{align}
where $\hat{e}$ is the polarization direction and $\alpha$ is the oscillation phase.
At leading order in the dark matter velocity, the effective electric field is
\begin{align}\label{eq:DP_electric_field}
    \vec{E}_\DM(t) &= -\epsilon\partial_t\vec{X}(t) \nonumber \\
    &= \epsilon\sqrt{2\rho_\DM}\,\hat{e}\sin(m_\DM t+\alpha) .
\end{align}
Thus, kinetic mixing produces an AC electric field with frequency determined by the dark matter mass $m_\DM$, and amplitude dictated by the dark matter density $\rho_\DM$ and kinetic mixing $\epsilon$.
Existing constraints exclude ${\epsilon\gtrsim10^{-11}}$ at MHz--GHz frequencies~\cite{Caputo:2021eaa, AxionLimits}.
Combined with the known dark matter density $\rho_\DM$, this implies that the electric field magnitude must be no larger than $\SI{4e-8}{\volt\per\metre}$, and thus a potential difference of $\SI{4e-12}{\volt}$ across capacitor plates separated by $\SI{100}{\micro\metre}$~\cite{Chen:2022quj}.

\subsection{\label{sec:DP_shield}Effective electric field inside the shield}

External electromagnetic radiation can excite the qubit and produce backgrounds that obscure a dark matter signal.
Shielding suppresses this radiation and improves sensitivity to weak dark matter drives by reducing these backgrounds.
A conducting shield, however, also responds to the dark photon field and suppresses the signal at low frequencies, as we show below.

The conducting walls of a cavity surrounding the qubit respond to the dark photon field by generating an ordinary electric field $\vec{E}_\mathrm{EM}$.
The qubit senses the total effective field ${\vec{E}_\mathrm{eff}=\vec{E}_\DM+\vec{E}_\mathrm{EM}}$.
We use the cylindrical cavity model of Refs.~\cite{Chaudhuri:2014dla, Chen:2022quj}, with radius $R$ and infinite length.
The capacitor plate is assumed to be normal to the cylinder axis.
For an on-axis qubit, let $E_x(t)$ be the component of $\vec{E}_\mathrm{eff}(t)$ along the plate normal.
Its amplitude relative to the corresponding DP component defines the package coefficient $\kappa$,
\begin{align}\label{eq:DP_shield_field}
    E_x(t) &= E_x\sin(m_\DM t+\alpha) , \\
    E_x &= \kappa\epsilon\sqrt{2\rho_\DM}\cos\Theta ,
\end{align}
where $\Theta$ is the angle between $\hat{e}$ and the plate normal.
In the perfectly conducting approximation, away from cavity resonances, the package coefficient is
\begin{align}\label{eq:kappa}
    \kappa &= 1-\frac{1}{J_0(m_\DM R)} ,
\end{align}
where $J_0$ is the Bessel function of the first kind.
For ${m_\DM R\ll1}$, this gives $\kappa\simeq-(m_\DM R)^2/4$, so shielding suppresses the electric field at low frequencies.
The sign of $\kappa$ specifies the relative phase, while its magnitude determines the field strength.
Near a cavity resonance, corresponding to a zero of $J_0$, the lossless expression is replaced by a response that includes cavity losses, with quality factor ${Q_c\simeq10^6}$, and the finite dark matter linewidth, ${Q_\DM\simeq10^6}$.\footnote{
    Near the $n$th zero $x_n$ of $J_0$, that is, near ${m_\DM=\omega_n\equiv x_n/R}$, losses move the pole of $\kappa$ to ${\omega_n-i\omega_n/(2Q_c)}$.
    Averaging $\abs{\kappa}^2$ over a Lorentzian dark matter line of quality factor $Q_\DM$ centered on the resonance gives ${\kappa_\mathrm{eff}^2\propto Q_c(Q_c^{-1}+Q_\DM^{-1})^{-1}}$.
}
Below, we use $R=\SI{5}{\centi\metre}$ as a benchmark.

We focus on the capacitive electric coupling below; \cref{app:Bfield} discusses the magnetic coupling and the conditions under which it can be neglected.

\subsection{\label{sec:DP_drive}Interaction Hamiltonian}

The effective electric field changes the voltage across the capacitor plates, providing a coherent drive of the qubit~\cite{Chen:2022quj}.
For a plate separation $d$, the voltage perturbation is
\begin{align}\label{eq:DP_voltage}
    \Delta V(t) &= d E_x\sin(m_\DM t+\alpha) .
\end{align}
Using ${\hat{n}=C\hat{V}/(2e)}$, where $e$ is the positive elementary charge, the corresponding perturbation of the fluxonium Hamiltonian is
\begin{align}\label{eq:delH_E}
    \Delta\hat{\mathcal{H}}(t) &= \frac{1}{2}C(\hat{V}+\Delta V)^2-\frac{1}{2}C\hat{V}^2 \nonumber \\
    &= 2e d E_x\sin(m_\DM t+\alpha)\,\hat{n} + \cdots.
\end{align}
The omitted term is proportional to the identity and does not affect the qubit dynamics.
The charge operator has vanishing diagonal matrix elements in stationary states, and the relative phase of $\ket{0}$ and $\ket{1}$ can be chosen such that $\mel{1}{\hat{n}}{0}$ is real and positive.
Projection onto these two states then gives
\begin{align}\label{eq:DP_interaction}
    \hat{\mathcal{H}}_\mathrm{int}(t) &= 2\eta\sin(m_\DM t+\alpha)\hat{\sigma}_x , \\
    \eta &= e d E_x\abs*{\!\mel{1}{\hat{n}}{0}} \nonumber \\
    &= e d\kappa\epsilon\sqrt{2\rho_\DM}\cos\Theta\,
    \abs*{\!\mel{1}{\hat{n}}{0}} . \label{eq:DP_eta}
\end{align}
The fluxonium matrix element therefore determines the strength of the dark matter drive.

We consider the resonant response, ${m_\DM=\omega_0=2\pi\nu}$.
In the interaction picture of \cref{sec:open_system}, the rotating wave approximation gives
\begin{align}\label{eq:DP_RWA}
    \hat{\mathcal{H}}_I(t) &= e^{i\hat{\mathcal{H}}_0t}
    \hat{\mathcal{H}}_\mathrm{int}(t)e^{-i\hat{\mathcal{H}}_0t} \nonumber \\
    &\simeq \eta\left(\sin\alpha\,\hat\sigma_x-\cos\alpha\,\hat\sigma_y\right) .
\end{align}
This approximation discards terms oscillating at $2\omega_0$ and assumes ${\abs{\eta},T_1^{-1},T_2^{-1}\ll\omega_0}$. 

We denote the single-qubit quantum channel describing both the coherent drive and noise by $\mathcal E_t$, defined through
\begin{align}\label{eq:single_qubit_channel}
    \rho_I(t)&=\mathcal E_t[\rho_I(0)] .
\end{align}
This channel is generated by \cref{eq:lindblad_qubit} with the drive Hamiltonian in \cref{eq:DP_RWA}.
\cref{app:population_response} derives the general resonant response at finite $T_1$ and $T_2$.
Using these results, \cref{sec:measurement} determines the optimal interrogation time for population measurements.

\section{\label{sec:measurement}Sensing protocols and response}

Here, we introduce the measurement protocols for uncorrelated qubits and qubits entangled in a GHZ state in \cref{sec:measurement_protocols}.
We then lay out how dark matter would affect two-level sensors, providing a common statistical framework in \cref{sec:measurement_general}, and details for each protocol in \cref{sec:independent,sec:entangled}.

\subsection{\label{sec:measurement_protocols}Measurement protocols}

\begin{figure*}[t]
    \centering
    \input{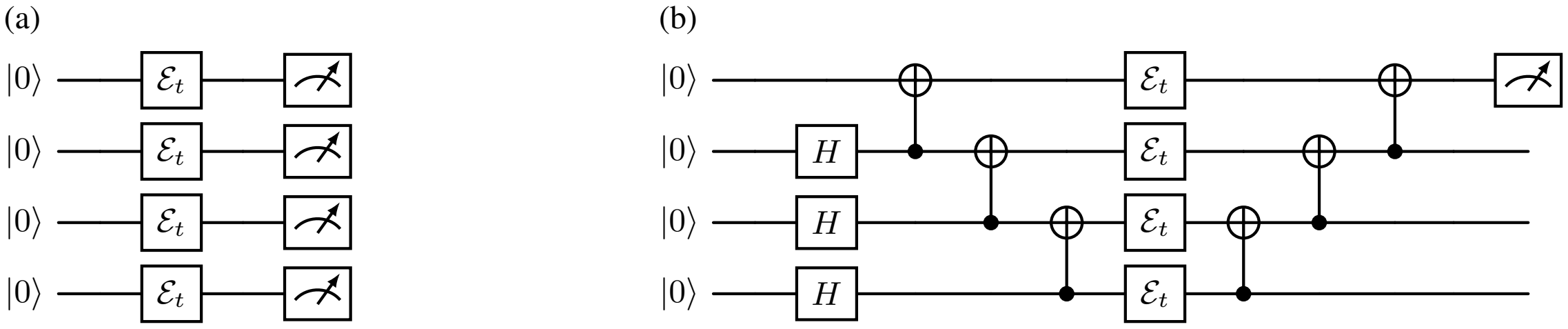}
    \caption{(a) Measurement protocol for four uncorrelated qubits, each individually read out.
    (b) Measurement protocol for four qubits entangled in a GHZ state.
    In both protocols, each qubit evolves independently during sensing under the single-qubit channel $\mathcal E_t$ defined in \cref{eq:single_qubit_channel}, including the dark matter drive and local noise.}
    \label{fig:measurement_protocols}
\end{figure*}

We compare two protocols, shown in \cref{fig:measurement_protocols}: uncorrelated qubits, each read out individually, and qubits entangled in a GHZ state, read out through a parity measurement.

In the uncorrelated protocol, each qubit is initialized in the ground state, evolves for a sensing time $t$ according to $\mathcal E_t$, and is read out individually in the energy basis~\cite{Chen:2022quj, Chen:2024aya}, as shown in \cref{fig:measurement_protocols}(a) for ${n_q=4}$.

Entangling $n_q$ qubits can enhance the phase sensitivity of the measurement beyond the standard quantum limit.
We consider $n_q$ identical qubits prepared in a maximally entangled $\ket{\GHZ_+}$ state~\cite{Chen:2023swh, Ito:2023zhp, Chen:2024aya},
\begin{align}\label{eq:ghz_state}
    \ket{\GHZ_+} = \frac{\ket{+}^{\otimes n_q} + \ket{-}^{\otimes n_q}}{\sqrt{2}} ,
\end{align}
where ${\ket{\pm}=(\ket{0}\pm\ket{1})/\sqrt{2}}$.
The state can be prepared using a combination of CNOT and Hadamard gates~\cite{Chen:2023swh, Chen:2024aya}.
During the sensing interval, all qubits are driven by the same dark matter field, which is spatially uniform over the apparatus (\cref{sec:DP_kinetic}), so each qubit experiences the drive $\hat{\mathcal{H}}_I$ of \cref{eq:DP_RWA}.
We model the noise as independent and local to each qubit, with identical relaxation and dephasing times.
Finally, we perform parity mapping by applying the preparation CNOTs in reverse order, as illustrated in \cref{fig:measurement_protocols}(b) for ${n_q = 4}$.
For any sensing state, this operation maps the even and odd excitation sectors to the ground and excited states of a single readout qubit, respectively.

A positive outcome means detecting the excited state of an individual qubit in the uncorrelated protocol, or of the readout qubit after parity mapping in the GHZ protocol.

\subsection{\label{sec:measurement_general}Common statistical framework}

The time evolution of a qubit is determined by three main timescales: the relaxation $T_1$, the decoherence $T_2$, and the inverse signal $\eta^{-1}$.
In previous dark matter studies, the measurement time was taken to be the shortest of the relevant coherence times, such as $T_1$, $T_2$, and $\tau_\DM$.
Here, we determine the optimal interrogation time $t_\ast$ that maximizes sensitivity for coherent signals and given qubit noise and error parameters, and then impose the dark matter coherence limit to obtain the optimal sensing time $\tau$.
In this subsection, we develop a common formalism for the uncorrelated and GHZ protocols, which are discussed separately in \cref{sec:independent,sec:entangled}.


Let $\Ptot(t)$ be the probability of a positive outcome for the chosen protocol, including both the dark matter signal $\Psig(t)$ and noise effects $\Pbkg(t)$.
We use the same notation for the general quantities in either protocol.
We define the signal as the excess-over-background probability,
\begin{align}\label{eq:population_signal}
    \Psig(t) &\equiv \Ptot(t)-\Pbkg(t) ,\\
    \Pbkg(t) &= \!\eval*{\Ptot(t)}_{\eta=0} .
\end{align}
Since the population readout has a quadratic response to the weak drive, we parametrize the signal probability as
\begin{align}\label{eq:population_weak_signal}
    \Psig(t) &\simeq \eta^2\mathcal S(t)+\mathcal{O}(\eta^4) ,
\end{align}
where $\mathcal{S}(t)$ is the response coefficient, which depends on the protocol as well as $T_1$, $T_2$, and $\zeq$.
These probabilities describe the outcome before readout and control errors are included.
We represent readout and control errors by an effective symmetric error probability $\peff$ for the measured binary outcome.
The observed probabilities of a positive outcome with and without the signal are respectively
\begin{align}\label{eq:population_readout}
    q(t) &= \peff+(1-2\peff) \Ptot(t) , \\
    b(t) &= \peff+(1-2\peff) \Pbkg(t). \label{eq:population_background}
\end{align}

Let $\Ntry$ be the total number of statistically independent binary measurements in a frequency bin with observing time $\Tbin$.
The protocol-specific expressions for $\Ntry$ and $\peff$ are given in \cref{sec:independent,sec:entangled}.
Neglecting preparation, readout, and reset times, ${\Ntry\propto1/t}$ at fixed $\Tbin$, so $t\Ntry$ is independent of the interrogation time.
We focus on the regime ${\Ntry \peff \gg1}$, in which the background count distribution is approximately Gaussian even when thermal excitation is negligible.\footnote{If readout errors and thermal excitation are sufficiently suppressed that ${\Ntry b(t)\lesssim1}$, sensitivity should be evaluated with hypothesis tests using the count likelihood, for example a likelihood-ratio test~\cite{Cowan:2010js}.
At small counts, the distribution of the test statistic should be evaluated exactly or by simulation, rather than relying on asymptotic formulas.
Discovery tests the background-only hypothesis, whereas upper limits test signal-plus-background hypotheses.
Small $\peff$ alone does not imply few background counts when thermal excitation is appreciable.}
We assume that the background and readout probabilities are calibrated, with negligible uncertainty compared with counting fluctuations.
The expected signal excess and the background variance are respectively
\begin{align}\label{eq:population_count_variance}
    \Nsig(t)&=\Ntry \left[q(t)-b(t)\right] \nonumber \\
    &=(1-2\peff) \Ntry \Psig(t) , \\
    \sigma_0^2(t)&=\Ntry b(t)[1-b(t)] .
\end{align}
For a weak signal, ${(1-2\peff) \Psig\ll b}$, we estimate the local significance by the excess in units of the background standard deviation $\sigma_0$.
Using \cref{eq:population_weak_signal} gives
\begin{align}\label{eq:population_significance}
    \frac{\Nsig(t)}{\sigma_0(t)}
    &\simeq (1-2\peff)\eta^2\sqrt{t\,\Ntry\,\mathcal J(t)} ,
\end{align}
where we capture the time evolution of the signal-to-noise ratio in the factor
\begin{align}
    \mathcal J(t)&\equiv
    \frac{\mathcal S(t)^2}{t\,b(t)[1-b(t)]} . \label{eq:population_count_objective}
\end{align}
The optimal interrogation time $t_\ast$ and the sensing time $\tau$ used in our setup are therefore independent of the signal amplitude within this approximation:
\begin{align}
    t_\ast &= \underset{t>0}{\operatorname{arg\,max}}\,\mathcal J(t) , \label{eq:population_time_optimum} \\
    \tau &\equiv \min(t_\ast,\tau_\DM) . \label{eq:population_sensing_time}
\end{align}
The dark matter coherence cutoff is discussed in \cref{app:population_response}.
\Cref{eq:population_high_time,eq:population_low_time,eq:tstar_entangled} give asymptotic solutions in the specified limits.
In the crossover regions and at other parameter values, we determine $t_\ast$ by numerically maximizing $\mathcal J(t)$.

We note that the optimization of the sensing interval we perform is valid for fixed time spent per frequency bin $\Tbin$.
If instead the number of measurements $\Ntry$ were held fixed, one would maximize $t\mathcal J(t)$ rather than $\mathcal J(t)$, resulting in a longer optimal interrogation time, since the first and second derivatives of $t \mathcal{J}(t)$ obey ${\!\eval*{\dd{(t\mathcal{J})}/\dd{t}}_{t_\ast} = \mathcal{J}(t_\ast) > 0}$ and ${\eval*{\dd[2]{(t\mathcal{J})}/\dd{t^2}}_{t_\ast} < 0}$, respectively.

\subsection{\label{sec:independent}Uncorrelated qubits}

For an individual qubit on resonance, substituting \cref{eq:DP_RWA} into \cref{eq:lindblad_qubit} gives the Bloch equations at arbitrary signal phase $\alpha$,
\begin{align}
    \dot{x} &= -x/T_2-2\eta z\cos\alpha ,\nonumber \\
    \dot{y} &= -y/T_2-2\eta z\sin\alpha , \nonumber\\
    \dot{z} &= -(z-\zeq)/T_1 + 2\eta(x\cos\alpha+y\sin\alpha) .\label{eq:bloch_eta}
\end{align}
For a qubit initialized in the ground state, transverse rotations relating different $\alpha$ leave the excitation probability $P_{0\to1}(t)=[1+z(t)]/2$ unchanged, so the population response is independent of $\alpha$.
Without noise, it becomes ${P_{0\to1}(t)=\sin^2(\eta t)}$, which reduces to $\eta^2t^2$ for ${\abs{\eta}t\ll1}$.

This phase independence makes population readout suitable for DM searches with an unknown signal phase.
Measurements that exploit transverse coherence can improve sensitivity, but their implementation must account for the unknown signal parameters.\footnote{
    For a weak drive, transverse readout has a linear response in $\eta$, but the most sensitive axis depends on the unknown phase.
    Using this response requires accounting for the phase in the measurement and analysis, for example by measuring both transverse quadratures or using adaptive readout~\cite{Chigusa:2026pgv}.
}

For $n_q$ uncorrelated qubits, the total number of measurements in a frequency bin is ${\Ntry=n_q\Nrep=n_q\Tbin/t}$, where ${\Nrep=\Tbin/t}$ is the number of measurements per qubit at a specific frequency.
We take ${\peff=p_r}$, where $p_r$ is the symmetric readout error probability, and use the benchmark ${p_r=\SI{0.1}{\percent}}$.
$\Pbkg(t)$ is given by the thermal excitation probability in \cref{eq:thermal_background}.

Fluxonium qubits have resonant frequencies that can lie in the megahertz regime, where appreciable thermal excitation modifies the population background.
We therefore distinguish frequencies above and below the thermal scale ${\nu_T=k_BT_{\rm phys}/h}$ (${\omega_T = k_B T_{\rm phys}}$), where thermal excitations become appreciable, and show how this affects the response and optimal interrogation time.
Numerically, at a physical qubit temperature of ${T_{\rm phys}=\SI{10}{\milli\kelvin}}$, the scale distinguishing the low- and high-frequency regimes is ${\omega_T/(2\pi)\simeq\SI{0.21}{\giga\hertz}}$.
We summarize the response and optimal interrogation time in these two limits below, with the derivations given in \cref{app:population_high,app:population_low}, which differ in both regimes from the optimum ${t_\ast=T_2/2}$ of Ramsey frequency estimation under pure dephasing~\cite{Huelga:1997mw}.

\begin{figure*}[ttt]
    \centering
    \includegraphics[width=\linewidth]{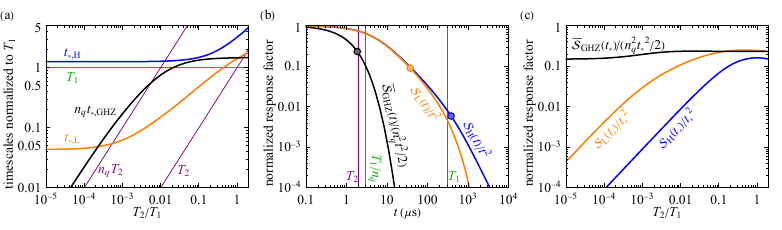}
    \caption{
    Timescales and normalized response factors for uncorrelated qubits with frequencies above and below the thermal scale $\omega_T$ in blue and orange (labeled ``H'' and ``L''), respectively, as well as for $n_q = 100$ qubits entangled in a GHZ state in black.
    The low-frequency regime uses the readout error rate $p_r = \SI{0.1}{\percent}$ and the GHZ regime uses $\peff^\GHZ$ from \cref{eq:entangled_effective_error}.
    The timescales $T_1$ (green thin lines) and $T_2$ (purple thin lines) are shown for comparison.
    (a) Optimal interrogation time $t_\ast$, obtained by maximizing $\mathcal J(t)$ in \cref{eq:population_count_objective}, as a function of $T_2/T_1$.
    (b) Normalized response factors $\mathcal S(t)/t^2$ for uncorrelated qubits and $\overline{\mathcal S}_\GHZ(t)/(n_q^2t^2/2)$ for the GHZ state, as functions of interrogation time $t$, for $T_1 = \SI{300}{\micro\second}$ and $T_2 = \SI{2}{\micro\second}$.
    The dots represent the optimal interrogation time $t_\ast$.
    (c) Normalized response factor at the optimal interrogation time $t_\ast$, as a function of $T_2/T_1$.
    }
    \label{fig:response_factor}
\end{figure*}

\subsubsection{High-frequency regime}

For ${\omega_0\gg\omega_T}$, thermal excitation is negligible, so ${\zeq\simeq-1}$, ${\Pbkg \simeq 0}$, and ${b_\text{H}(t)\simeq p_r}$.
We solve the Bloch equations \cref{eq:bloch_eta} and obtain the response coefficient
\begin{align}\label{eq:population_high_frequency}
    \mathcal S_{\rm H}(t) &= 2T_1T_2\left[
    1-\frac{T_1e^{-t/T_1}-T_2e^{-t/T_2}}{T_1-T_2}
    \right] ,
\end{align}
which reduces to ${\mathcal S_{\rm H}(t)=2T_1^2[1-(1+t/T_1)e^{-t/T_1}]}$ for ${T_1=T_2}$.
The optimal interrogation time has the limiting forms
\begin{align}\label{eq:population_high_time}
    t_{\ast,\text{H}}&\simeq
    \begin{cases}
        1.3\,T_1 , & T_1 \gg T_2 \\
        3.2\,T_1 , & T_1=T_2
    \end{cases}
\end{align}
Thus, the optimum remains of order $T_1$ even when $T_2$ is much shorter, as is typical for fluxonium qubits away from the flux-protected points.
$t_{\ast,\text{H}}$ is independent of the readout error $p_r$, and symmetric in the timescales $T_1$ and $T_2$.
In the sensitivity estimation, $t_{\ast,\text{H}}$ is determined numerically by maximizing $\mathcal{J}_\text{H}(t)$ for each value of $T_2/T_1$, as shown in \cref{fig:response_factor}(a).
Tunable transmon qubits operate only in the high-frequency regime, where previous work on their sensitivity to dark photons used $T_1$ as the qubit timescale~\cite{Chen:2022quj}; this choice agrees with \cref{eq:population_high_time} to within a factor of order unity.

\subsubsection{Low-frequency regime}

For ${\omega_0\ll\omega_T}$, thermal excitation and relaxation occur at nearly equal rates, so ${\zeq\simeq0}$ and ${\Pbkg(t)\simeq[1-e^{-t/T_1}]/2}$.
Thermal excitation of higher levels must remain negligible for the two-level description to apply.
For the heavy fluxonium device considered below, the lowest transition is near \SI{20}{\mega\hertz}, while the ground-to-second-excited-state transition is near \SI{3}{\giga\hertz}.
At ${T_{\rm phys}=\SI{10}{\milli\kelvin}}$, the equilibrium population of the second excited state is only about $6\times10^{-7}$ of the ground-state population.
We therefore retain the two-level approximation for $\Pbkg$ in the analysis below.

The response coefficient for the low-frequency regime is
\begin{align}\label{eq:population_low_frequency}
    \mathcal S_{\rm L}(t) &= \frac{2T_1^2T_2^2}{(T_1-T_2)^2}\biggl[e^{-t/T_2} \nonumber \\
    &\quad+\left(\frac{T_1-T_2}{T_1T_2}t-1\right)e^{-t/T_1}\biggr] .
\end{align}
The continuous limit at ${T_1=T_2}$ is ${\mathcal S_{\rm L}(t)=t^2e^{-t/T_1}}$.
For ${p_r\ll1}$, the optimal interrogation time has the limiting forms
\begin{align}\label{eq:population_low_time}
    t_{\ast,\text{L}}&\simeq
    \begin{cases}
        \sqrt{2T_1T_2+2p_rT_1^2} , & T_1\gg T_2 \\[1ex]
        1.4\,T_1 , & T_1=T_2
    \end{cases}
\end{align}
The first expression reduces to $\sqrt{2T_1T_2}$ for ${p_r\ll T_2/T_1}$ (dominated by the thermal background) and to $\sqrt{2p_r}\,T_1$ for ${T_2/T_1\ll p_r\ll1}$ (readout errors favor longer interrogation to reduce the number of readouts), as derived in \cref{app:population_low}.
Here, $t_{\ast,\text{L}}$ explicitly depends on the readout error $p_r$ for ${T_1 \gg T_2}$, and the optimal time is not symmetric under exchange of $T_1$ and $T_2$ due to the asymmetry introduced by $\Pbkg$.
In the sensitivity estimate, $t_{\ast,\text{L}}$ is determined numerically by maximizing $\mathcal{J}_\text{L}(t)$ for each value of $T_2/T_1$, as shown in \cref{fig:response_factor}(a).

\subsection{\label{sec:entangled}Qubits entangled in a GHZ state}

We use a subscript or superscript ``GHZ'' to represent quantities for the GHZ protocol.
Parity mapping transfers the excitation parity $\hat{\Pi}$ to the readout qubit, so
\begin{align}\label{eq:entangled_parity_readout}
    \Ptot^\GHZ(t)&=\frac{1-\ev*{\hat\Pi}_t}{2} , &
    \hat\Pi&=\bigotimes_{j=1}^{n_q}(-\hat\sigma_z^{(j)}) .
\end{align}
Here ${\ev*{\hat{\mathcal{O}}}_t\equiv\Tr \big[\rho_I^{(n_q)}(t)\hat{\mathcal{O}} \big]}$ is the expectation value in the full sensing state.
Independent local evolution under the channel defined in \cref{eq:single_qubit_channel} gives ${\rho_I^{(n_q)}(t)=\mathcal E_t^{\otimes n_q}(\rho_\GHZ)}$, where ${\rho_\GHZ=\dyad{\GHZ_+}}$.
In the noiseless limit, $\mathcal E_t(\rho)=\hat U(t)\rho\hat U^\dagger(t)$ and the full propagator is $\hat U(t)^{\otimes n_q}$.
The adjoint is defined by $\Tr\big[\hat {\mathcal{O}}\mathcal E_t(\rho)\big]=\Tr\big[\mathcal E_t^\dagger(\hat {\mathcal{O}})\rho\big]$, so we can evaluate the parity in the initial GHZ state:
\begin{align}\label{eq:entangled_channel_parity}
    \expval*{\hat\Pi}_t
    &=\Tr\!\left[\hat\Pi\,\mathcal E_t^{\otimes n_q}(\rho_\GHZ)\right]
        \nonumber \\
    &=\mel{\GHZ_+}{\hat A(t)^{\otimes n_q}}{\GHZ_+} ,
\end{align}
where ${\hat A(t)\equiv\mathcal E_t^\dagger(-\hat\sigma_z)}$.
In this Heisenberg picture, the sensing evolution is carried by $\hat A(t)$, and its GHZ expectation retains the initial correlations.

Each interrogation of $n_q$ entangled qubits produces one binary outcome, so ${\Ntry^\GHZ=\Tbin/t}$.
Unlike the uncorrelated protocol, GHZ preparation and parity mapping introduce gate errors in addition to readout errors.
The protocol requires $n_q-1$ Hadamard gates and $2(n_q-1)$ CNOT gates, with half of the CNOTs applied during state preparation and half after the sensing interval.
We denote the single- and two-qubit gate error probabilities by $p_\text{1op}$ and $p_\text{2op}$, respectively.
Counting every failed gate as an erroneous observed outcome gives the conservative effective error probability
\begin{align}\label{eq:entangled_effective_error}
    \peff^\GHZ &\simeq 1-(1-p_r)(1-p_1)^{n_q-1}(1-p_2)^{2(n_q-1)} , 
\end{align}
where we take ${p_r,p_\text{1op},p_\text{2op}\ll1}$.
We use ${p_\text{1op}=\SI{0.002}{\percent}}$ for single-qubit gates~\cite{Rower:2024rlc} and ${p_\text{2op}=\SI{0.08}{\percent}}$ for two-qubit gates~\cite{Ding:2023tpx}, with the same readout error ${p_r=\SI{0.1}{\percent}}$ as for uncorrelated qubits.
The gate error contribution can be reduced using quantum error correction, as studied in Ref.~\cite{Fukuda:2025afi}.

We summarize the background, signal response, and interrogation time below, with the derivations given in \cref{app:population_entangled}.
The exact background probability in this noise model is
\begin{align}\label{eq:Pbkg_entangled}
    \Pbkg^\GHZ(t) &= \frac{1}{2} \Big( 1 - e^{-n_q t/T_1} - (-{\zeq})^{n_q} (1 - e^{-t/T_1})^{n_q} \Big) .
\end{align}
In the weak-drive regime ${n_q\abs{\eta}t\ll1}$, the resonant signal is ${\Psig^\GHZ(t)\simeq\eta^2\mathcal S_\GHZ(t)}$.
For $n_q\gg1$ over the sensing interval $t\lesssim\min(T_1/n_q,T_2)$, the leading response is
\begin{align}\label{eq:population_entangled_response}
    \mathcal S_\GHZ(t) &= n_q^2\sin^2\alpha\,e^{-(n_q-2)t/T_1} \nonumber \\
    &\quad\times\left(\frac{e^{-t/T_2}-e^{-t/T_1}}{T_1^{-1}-T_2^{-1}}\right)^2
    +\mathcal O(n_q) .
\end{align}
For ${T_1=T_2}$, the ratio in parentheses becomes $t e^{-t/T_1}$, and the response simplifies to ${\mathcal{S}_\GHZ(t) \simeq \sin^2\alpha\, \mathcal{S}_L (n_q t)}$; the response of a GHZ state with $n_q$ qubits corresponds to a low-frequency qubit with a clock that runs a factor $n_q$ faster, and signal suppressed by $\sin^2\alpha$.
The factor $\sin^2\alpha$ reflects the transverse $x$ axis selected by the GHZ branches $\ket{\pm}^{\otimes n_q}$: the $\eta\sin\alpha\,\hat\sigma_x$ component of the drive gives opposite phases to these branches, producing the collective response.
Recall that in the uncorrelated protocol, the initial ground state and population readout are invariant under transverse rotations, so its response is independent of $\alpha$.
At short times, $\mathcal S_\GHZ(t)\simeq \sin^2\alpha\,(n_q t)^2$, giving a coherent enhancement over the single-qubit response $\mathcal S(t)\simeq t^2$.
The leading $n_q^2$ contribution vanishes for $\sin\alpha=0$.
For a uniformly distributed signal phase, we use the phase-averaged response $\overline{\mathcal S}_\GHZ(t)$, obtained by replacing $\sin^2\alpha$ by $1/2$ in this leading term.

The background in \cref{eq:Pbkg_entangled} is independent of $T_2$.
Even at ${\omega_0\gg\omega_T}$, relaxation of the initially excited components of the GHZ state produces a nonzero background during sensing.
The observed background $b_\GHZ(t)$ follows from \cref{eq:population_background} with ${\peff=\peff^\GHZ}$.

The growth of the $n_q^2$ contribution is limited by relaxation of the GHZ correlations at ${t\sim T_1/n_q}$ or dephasing at $t\sim T_2$.
On this interval, the last term in \cref{eq:Pbkg_entangled} is negligible at large $n_q$, so both the high- and low-frequency regimes have $\Pbkg^\GHZ(t)\simeq[1-e^{-n_qt/T_1}]/2$.
For ${\peff^\GHZ\ll1}$, using this common background and the phase-averaged response in \cref{eq:population_count_objective} gives the limiting forms
\begin{align}\label{eq:tstar_entangled}
    t_{\ast,\GHZ}&\simeq
    \begin{cases}
        1.4\,\frac{T_1}{n_q} , & \frac{T_1}{n_q}\ll T_2 , \\[1ex]
        1.3\,T_2 , & T_2\ll\frac{T_1}{n_q} ,\quad \peff^\GHZ\ll\frac{n_qT_2}{T_1} , \\[1ex]
        2.3\,T_2 , & T_2\ll\frac{T_1}{n_q} ,\quad \frac{n_qT_2}{T_1}\ll\peff^\GHZ .
    \end{cases}
\end{align}
The last two cases have backgrounds dominated by relaxation and by readout and gate errors, respectively.
For the benchmark ${n_q=100}$ and ${\peff^\GHZ\simeq0.16}$, we evaluate the crossovers numerically; the intermediate regime in \cref{eq:tstar_entangled} is not well separated.
In units of ${\min(T_1/n_q,T_2)}$, $t_{\ast,\GHZ}$ is smallest at the crossover ${T_2=T_1/n_q}$, where relaxation and dephasing act together: ${t_{\ast,\GHZ}\approx0.76\,T_1/n_q}$, or $0.67\,T_1/n_q$ for ${\peff^\GHZ\to0}$, compared with 1.3--2.3 in the limits of \cref{eq:tstar_entangled}.
For this protocol, the sensing time is ${\tau_\GHZ=\min(t_{\ast,\GHZ},\tau_\DM)}$.
These estimates concern the $n_q^2$ contribution relevant for very large GHZ states; the complete response, including terms subleading in $n_q$, will be presented in Ref.~\cite{Chigusa_Moore}.
\Cref{fig:response_factor}(a) shows that the measurement timescale $t_{\ast,\GHZ}$ is always shorter than $t_{\ast,\text{H/L}}$ for uncorrelated qubits, as expected.
A previous study with tunable transmon qubits set ${\tau_\GHZ \simeq \tau_\DM \lesssim T_1/n_q}$~\cite{Chen:2024aya}; \cref{eq:tstar_entangled} shows that $T_2$ can also limit the GHZ sensing time when it is shorter than $T_1/n_q$.

In realistic devices, $T_1$, $T_2$, and $\mel{1}{\hat{n}}{0}$ vary from qubit to qubit.
The drive amplitude then differs between qubits, so that the GHZ phase grows as $\tau\sum_{i=1}^{n_q}\eta_i$ instead of $n_q\eta\tau$, and the spread in $T_{1,i}$ and $T_{2,i}$ reduces the coherence of the entangled state below the uniform prediction.

\subsection{\label{sec:normalized}Normalized response}

The signal probability, or weak-drive signal excess, is ${\Psig(t)\simeq\eta^2\mathcal{S}(t)}$ for uncorrelated qubits and ${\Psig^\GHZ(t)\simeq\eta^2\overline{\mathcal{S}}_\GHZ(t)}$ for a GHZ state.
Relaxation and dephasing suppress these signals below their values without decoherence, $\eta^2t^2$ and $n_q^2\eta^2t^2/2$, respectively, where the factor $1/2$ is the phase average of $\sin^2\alpha$.
We quantify this suppression by the normalized response factors ${\mathcal{S}(t)/t^2\leq1}$ and ${\overline{\mathcal{S}}_\GHZ(t)/(n_q^2t^2/2)\leq1}$.

Using \cref{eq:DP_eta} and \cref{eq:population_weak_signal}, the weak-drive signal excess for a qubit is
\begin{align}\label{eq:Psig}
    \Psig(t) &= 0.38\, \kappa^2 \cos^2\Theta  
    \left(\frac{\epsilon}{10^{-11}}\right)^2 \nonumber \\
    &\times \frac{\rho_\DM}{\SI{0.45}{\giga\electronvolt\per\cubic\centi\metre}} 
    \left(\frac{d}{\SI{100}{\micro\metre}}\right)^2  
    \left(\frac{t}{\SI{100}{\micro\second}}\right)^2 \nonumber \\
    &\times \abs*{\!\mel{1}{\hat{n}}{0}}^2 \frac{\mathcal S(t)}{t^2} .
\end{align}
Here, ${d \sim \SI{100}{\micro\metre}}$ is a typical scale for the capacitor plates~\cite{Nguyen:2018den, Somoroff:2021elj} and ${t \sim \SI{100}{\micro\second}}$ is a reasonable interrogation time (see \cref{fig:response_factor}(b)).
In this panel, all response coefficients ($\mathcal S_{\rm L}$, $\mathcal S_{\rm H}$, and $\bar{\mathcal{S}}_\GHZ$) scale as $t^2$ at short times, for ${t \ll \min(T_1(/n_q),T_2)}$.
For uncorrelated qubits and ${t \gtrsim \min(T_1, T_2)}$, this factor then decreases due to relaxation and dephasing.
Specifically, for ${T_2 \lesssim t \lesssim T_1}$, the scaling of the response factor becomes ${\mathcal{S}_\text{H/L} \propto t}$.
At longer times, for ${t \gtrsim T_1}$, the high-frequency factor $\mathcal{S}_\text{H}$ becomes constant in time, while the low-frequency factor follows ${\mathcal{S}_\text{L} \propto t e^{-t/T_1}}$.
Meanwhile, the GHZ state response factor $\bar{\mathcal{S}}_\GHZ$ depends on whether $T_1/n_q$ or $T_2$ is the shortest timescale.
For ${T_2 \ll t \ll T_1/n_q}$ (dephasing stops the phase from growing), it becomes constant, while for ${T_1/n_q \ll t \ll T_2}$ (the GHZ state relaxes), it falls off as ${\bar{\mathcal{S}}_\GHZ \propto t^2 e^{-n_q t/T_1}}$.
Finally, for either timescale regime and longer exposure times ${t \gg \max(T_1/n_q, T_2)}$, the GHZ response coefficient falls as ${\mathcal{S}_\GHZ \propto e^{-n_q t/T_1}}$.

Without fixing the values of $T_1$ and $T_2$, \cref{fig:response_factor}(c) presents the normalized response factors evaluated at the optimal interrogation time, ${\mathcal S(t_\ast)/t_\ast^2}$ for uncorrelated qubits and ${\overline{\mathcal S}_\GHZ(t_{\ast,\GHZ})/(n_q^2t_{\ast,\GHZ}^2/2)}$ for the GHZ state, as a function of the ratio $T_2/T_1$.
For all values of $T_1$ and $T_2$, the normalized response factor is suppressed with respect to unity.
When the dark matter coherence time is the shortest timescale (${\tau = \tau_\DM}$ instead of ${\tau = t_\ast}$), the sensing time is shortened and the normalized response factor is less suppressed.
For the GHZ state, contrary to uncorrelated qubits, the response factor is largely insensitive to the ratio $T_2/T_1$.
Thus, the normalized GHZ response at $t_{\ast,\GHZ}$ varies little between devices with different $T_2/T_1$, although the sensitivity still depends on $T_1$ and $T_2$ through $t_{\ast,\GHZ}$.

\subsection{\label{sec:detuning}Detuning and bandwidth}

In practice, the dark matter mass is unknown, so the qubit cannot be tuned exactly to the resonance ${m_\DM=\omega_0}$ assumed in \cref{sec:DP_drive}.
We now allow a finite detuning ${\delta=m_\DM-\omega_0}$ to determine the measurement bandwidth.
As derived in \cref{app:population_detuning}, detuning enters the local transverse evolution through the replacement ${T_2^{-1}\to T_2^{-1}+i\delta}$ for both protocols.

For uncorrelated qubits, the signal at the sensing time ${t=\tau}$ has an angular-frequency half-width at half-maximum ${\abs{\delta}_{1/2}=\mathcal O(1/t_d)}$, where ${t_d=\min(T_2,\tau_\DM)}$, in both thermal regimes.
The bandwidth is therefore set by the shorter of the transverse coherence time and the dark matter coherence time.

For the GHZ protocol, the phase-averaged signal at ${t=\tau}$ has an angular-frequency half-width at half-maximum ${\abs{\delta}_{1/2}=\mathcal O(1/t_{d,\GHZ})}$, where ${t_{d,\GHZ}=\min(T_1/n_q,T_2,\tau_\DM)}$.
The additional scale $T_1/n_q$ reflects decay of the GHZ parity, which can shorten the sensing interval and broaden the bandwidth.

\section{\label{sec:sensitivity}Frequency scanning and sensitivity}

Here, we apply the general response $\mathcal{S}(t)$ and the optimal interrogation time $t_\ast$ from \cref{sec:measurement} to fluxonium qubits, described in \cref{sec:fluxonium}.
We use these devices to place sensitivity estimates on dark photon dark matter, which interact with fluxonium qubits through the effect described in \cref{sec:DP_DM}.
We first define the frequency bins and the exposure per bin (\cref{sec:frequency_coverage}) and present the sensitivity of representative devices (\cref{sec:device_sensitivity}).
We then quantify the new parameter space that these devices probe with a discovery area (\cref{sec:discovery_area}) and compare the protocols through the scan rate (\cref{sec:scan_rate}).

\subsection{\label{sec:frequency_coverage}Frequency coverage and exposure}

Since the dark photon mass $m_\DM$ and its coupling to electromagnetism $\epsilon$ are unknown, it is important to be able to cover a range of masses and coupling strengths.
Given a device with continuous operation over time $\mathcal{T}$ to cover a large frequency range ${\Delta \nu = \nu_\text{max} - \nu_\text{min}}$, the time spent per frequency bin $\nu_i$ is obtained as ${\Tbin = \mathcal{T}/ \nbin}$, with the total number of frequency bins $\nbin$ defined through
\begin{align}\label{eq:bin_width}
    \Delta \nu = \sum_{i=1}^{\nbin} \frac{1}{\pi t_{d}(\nu_i)} , \quad \Leftrightarrow \quad \nbin = \int_{\nu_\text{min}}^{\nu_\text{max}} \dd{\nu} \pi t_d(\nu) ,
\end{align}
where we take each bin to have a width $\delta \nu_i$ given by one full width at half maximum of the Lorentzian response. 
For instance, scanning ${\phi_\ext/(2\pi)\in[0,0.5]}$ covers the full range accessible to a fluxonium qubit.
The equation above with the use of $t_{d,\GHZ}$ to define $\nbin^\GHZ$ gives the equivalent quantities for a GHZ state.

\subsection{\label{sec:device_sensitivity}Sensitivity of existing fluxonium devices}

\begin{figure*}[ttt]
    \includegraphics[width=\linewidth, clip, trim= 0 0 0.1cm 0]{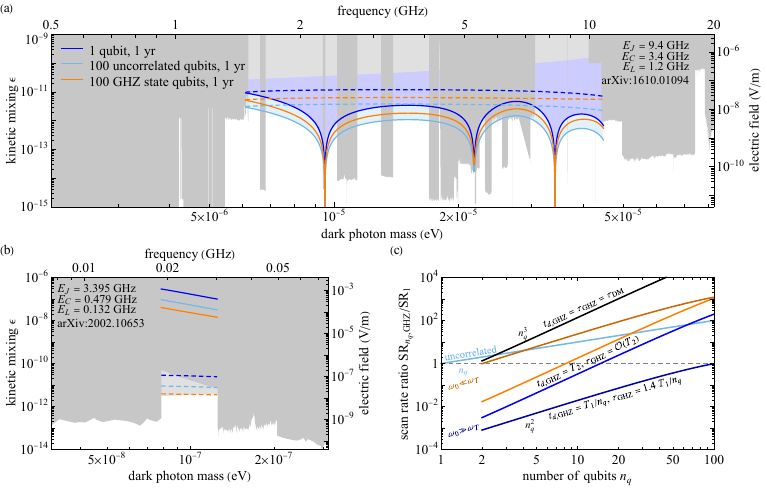}
    \caption{
    (a) Sensitivity of a light fluxonium qubit, device A from Ref.~\cite{Kou:2016spm}, to a small electric field induced by dark photon dark matter through ``kinetic mixing'', for external flux ${\phi_\ext/(2\pi)\in[0.20,0.48]}$.
    The parameters of the fluxonium Hamiltonian are given in the panel.
    Solid lines assume that the qubits are housed on the axis of a cylindrical cavity of radius \SI{5}{\centi\metre}, whose response through $\kappa$ in \cref{eq:kappa} produces the resonances; dashed lines use ${\kappa=1}$, the dark photon field without the response of the cavity walls.
    Light gray shows the constraints from resonant conversion in the early universe~\cite{Arias:2012az, Witte:2020rvb}, which Ref.~\cite{Hook:2025pbn} argues are much weaker; dark gray shows the other existing constraints~\cite{Caputo:2021eaa, AxionLimits}, none of which relies on resonant conversion in the early universe.
    (b) Sensitivity of a heavy fluxonium~\cite{Zhang:2020nrk}, for external flux $\phi_\text{ext}/(2\pi) \in [0.495, 0.497]$, using the same colors and line styles as panel (a).
    (c) Scan rate gain by increasing the number $n_q$ of qubits, compared to the benchmark with a single qubit, for uncorrelated qubits at any frequency (light blue) and for a GHZ state with the inverse linewidth $t_{d,\GHZ}$ and sensing time $\tau_\GHZ$ labeled.
    Blue and orange lines show the high- and low-frequency regimes, ${\omega_0\gg\omega_T}$ and ${\omega_0\ll\omega_T}$, respectively.
    For the black line, $\tau_\DM$ is the shortest timescale, and the gain is the same in both regimes; for the blue and orange lines, $T_2$ is the shortest timescale, with ${\tau_\DM=30\,T_2}$ and ${T_2/T_1=3\times10^{-4}}$; for the darker blue and orange lines, $T_1/n_q$ is the shortest timescale, with ${T_1=T_2}$ and a large $\tau_\DM$.
    }
    \label{fig:wide_limits}
\end{figure*}

To evaluate the dark photon sensitivity of fluxonium qubits, we assume $\mathcal{T}=$ one year of continuous operation for a qubit setup at a base temperature of \SI{10}{\milli\kelvin}.
We further assume that the preparation, readout and reset times are short compared to the measurement time $\tau$.
In typical fluxonium devices, readout takes ${\sim\SI{800}{\nano\second}}$~\cite{Gebauer:2019fcp} and reset ${\sim\SI{250}{\nano\second}}$~\cite{Watanabe:2025sxh}, both short compared with the single-qubit timescales $T_1$, $T_2$, $\tau_\DM$, and thus $\tau$ (see \cref{fig:potential_times_mels}).\footnote{For the GHZ protocol, the gates for state preparation and parity mapping also take time, which for ${n_q=100}$ can be comparable to $\tau_\GHZ$. We neglect this time for simplicity, which makes the GHZ results optimistic in this respect.}
Furthermore, superconducting qubit gates must be recalibrated periodically, but a daily recalibration suffices: in Ref.~\cite{Rower:2024rlc} the error per gate remains below ${\sim10^{-5}}$ after \SI{34}{\hour}, and Ref.~\cite{Lin:2024pvs} maintained the error to no more than ${\sim2\times10^{-4}}$ over \SI{24}{\day}.
In the estimate below, we therefore assume that a daily calibration of the fluxonium devices costs only a small portion of the live time and can be neglected.

Our benchmark parameters are a capacitor plate separation ${d = \SI{100}{\micro\metre}}$ and qubit counts of ${n_q=1}$ and $100$ for uncorrelated qubits, as well as ${n_q = 100}$ qubits entangled in a GHZ state, following the approach in Refs.~\cite{Chen:2022quj, Chao:2024owf}.
GHZ states of more than 50 superconducting qubits have been achieved~\cite{Cao:2023hu, Liao:2024drq, Bao:2024jls}, and a GHZ state of more than 100 qubits has been reported in a recent preprint~\cite{Javadi-Abhari:2025zmf}.
We average over the dark-photon polarization, ${\ev*{\cos^2\Theta} = 1/3}$.
In addition, we consider a \SI{5}{\centi\metre} radius cylindrical cavity housing the qubits, which sets the package coefficient $\kappa$ in \cref{eq:kappa}; the cavity's quality factor $Q_c = 10^6$ caps $\kappa$ on the cavity resonances to physical values.

For sensitivity estimates in the regime of many background counts, we require a local five-standard-deviation excess in a frequency bin,
\begin{align}\label{eq:significance}
    \Nsig &\geq 5\sigma_0 ,
\end{align}
with the signal excess $\Nsig$ and the binomial standard deviation $\sigma_0$ of \cref{eq:population_count_variance}, for both protocols.

We investigated the sensitivity of over 200 fluxonium-type qubits to a dark photon dark matter signal using Paul Varosy's extensive database~\cite{FluxoniumGithub, fluxoniumdb}.
All the devices recorded in the database have been built, characterized, and the results are either published or available open-access.
For each device, we use the package \texttt{scqubits}~\cite{Chitta:2022hvr, Groszkowski:2021jjo} to compute the two lowest energy levels and the matrix elements as a function of external flux.
We then use \crefrange{eq:total_relaxation}{eq:G_dephasing} to determine $T_1$ and $T_2$, and compute the optimal interrogation time and signal-over-noise ratio.

Below, we treat separately the sensitivity of fluxonium qubits with resonance frequency above and below the thermal scale, $\omega_T/(2\pi) \simeq \SI{0.21}{\giga\hertz}$, and show one device from the database for each regime.
We show first that a light fluxonium in the high-frequency regime around $\SIrange{1}{10}{\giga\hertz}$ could cover roughly an order of magnitude in frequency, filling gaps in sensitivity left by many generations of experiments with exquisite precision.
Then, we present a heavy fluxonium which could close a sensitivity gap in the low-frequency regime, around $\SIrange{20}{30}{\mega\hertz}$.

\subsubsection{High-frequency regime}

\Cref{fig:wide_limits}(a) presents the discovery potential of a light fluxonium qubit, device A from Ref.~\cite{Kou:2016spm}, to the small kinetic mixing (or equivalently, electric field) of dark photons.
The qubit is scanned over \SIrange{1.5}{11}{\giga\hertz}, nearly its entire available external flux, ${\phi_\text{ext}/(2\pi) \in [0.20, 0.48]}$; among the devices in the database, this device and frequency window probe the largest new parameter space, as quantified in \cref{sec:discovery_area}.
With this device, even using a single fluxonium qubit, realistic cavity size and noise model, one could rule out a large span of parameter space.
The sharp dip features in the solid lines arise due to the resonance modes of the cylindrical cavity of radius \SI{5}{\centi\metre}; at $\sim\SI{1.5}{\giga\hertz}$, $|\kappa| \simeq 1$ and the solid and dashed lines meet.
The sensitivity for $n_q = 100$ uncorrelated qubits, shown as a light blue line, consistently lies a factor of $100^{1/4}$ below the one for a single qubit, since the sensitivity lines fix the ratio $\Nsig/\sigma_0 \propto \epsilon^2 \sqrt{n_q}$.
Meanwhile, the sensitivity for a GHZ state with $n_q = 100$ qubits lies between the sensitivities of $1$ and $100$ uncorrelated qubits and approaches that of a single qubit toward larger dark photon mass.
We explore in \cref{sec:scan_rate} why the sensitivity of $100$ uncorrelated qubits can be stronger than $100$ qubits in a GHZ state.

We now compare this projection with the existing constraints, shown in gray.
At frequencies above a gigahertz, current constraints already exclude multiple orders of magnitude in dark photon mass $m_\DM$ and coupling to photons (kinetic mixing $\epsilon$)~\cite{Caputo:2021eaa, AxionLimits}, mostly through bounds derived from cosmological observations and dedicated haloscope experiments.
Cosmological bounds cover a broad range of frequencies and are relatively smooth.
Haloscope experiments are known for their extreme sensitivity to small kinetic mixing at the expense of a narrow frequency sweep.
This is because they are made of high-Q microwave cavities, with quality factor of up to $\mathcal{O}(10^{10})$, with commensurate small bandwidth~\cite{Cervantes:2022gtv}.
The light gray region is the constraint from resonant conversion into photons in the early universe, which would distort the spectrum of the cosmic microwave background~\cite{Arias:2012az}; numerical simulations of the plasma recently suggested that this constraint is weaker by orders of magnitude~\cite{Hook:2025pbn}, which would open up parameter space that a light fluxonium could probe.
All experimental limits have been rescaled for the random polarization scenario, ${\ev*{\cos^2\Theta} = 1/3}$, and for the dark matter density ${\rho_\DM \simeq \SI{0.45}{\giga\electronvolt\per\centi\metre\cubed}}$, if necessary.
Depending on the configuration in \cref{fig:wide_limits}(a), the projected sensitivity lies below the existing limits over $\sim 60\%$ of the band \SIrange{1.5}{11}{\giga\hertz} in logarithmic frequency, whether or not the light gray region is counted.

\subsubsection{Low-frequency regime}

\Cref{fig:wide_limits}(b) shows the sensitivity of a heavy fluxonium qubit from Ref.~\cite{Zhang:2020nrk} to dark photons, using the package coefficient of the \SI{5}{\centi\metre} cavity in solid and ${\kappa = 1}$ in dashed.
Since $\kappa$ drops steadily with the mass for ${m_\DM \lesssim \SI{1e-5}{\electronvolt}}$ for this cavity, the signal is suppressed at lower frequencies.
Reaching ${\abs{\kappa}\gtrsim1}$ at \SI{20}{\mega\hertz} would require a cavity radius ${R\gtrsim\SI{3.6}{\metre}}$.
Furthermore, the thermal background ${\Pbkg\simeq(1-e^{-t/T_1})/2\simeq t/(2T_1)}$ at the optimal time ${t<T_1}$ exceeds the readout error $p_r$ by about two orders of magnitude, so the background standard deviation $\sigma_0$ increases by a factor $\sim10$.
This bears some resemblance to the ``neutrino fog'', where the signal from dark matter and neutrinos in a detector looks strongly alike; we name our low-frequency regime the ``thermal photon fog''.

The gray regions in \cref{fig:wide_limits}(b) are defined as in panel (a).
At frequencies below what most haloscopes can survey, measurements from the radio telescope LOFAR constrain $\SIrange{30}{80}{\mega\hertz}$~\cite{An:2023wij}, while the radio frequency spectrometer onboard the Parker Solar Probe heavily constrains frequencies below $\SI{20}{\mega\hertz}$~\cite{An:2024wmc}.
Between them, at small kinetic mixing, the $\SIrange{20}{30}{\mega\hertz}$ range is covered only by the light gray constraint from resonant conversion discussed above.
With the \SI{5}{\centi\metre} cavity, the heavy fluxonium does not reach the existing limits; with ${\kappa=1}$, it reaches into the light gray region but not beyond it, so it would probe new parameter space in this gap only if that constraint does not hold.

\subsection{\label{sec:discovery_area}Discovery area and frequency window}

The projections in \cref{fig:wide_limits} depend on the choice of device and on the flux window over which it is scanned.
For a window of width $\Delta\nu$ over which $t_d$ and $\tau$ vary slowly, \cref{eq:bin_width} gives ${\nbin \simeq \pi t_d \Delta \nu}$, and the number of repeated measurements is ${\Nrep=\Tbin/\tau \simeq \mathcal{T} / (\pi t_d \tau \Delta \nu)}$.
A longer inverse linewidth $t_d$ gives more but narrower bins, and less time per bin.

Since $T_1$, $T_2$, and $\tau_\DM$ are frequency dependent (see \cref{fig:potential_times_mels}(c)), the sensing time $\tau(\nu_i)$ at a specific scanning frequency $\nu_i$ is not constant with frequency and there is no simplified global form for the number of bins $\nbin$.
However, two qualitatively different cases are available: $t_d, \tau$ are both constant, for example when $T_2$ is the shortest timescale, and ${t_d \simeq \tau \propto 1/\nu}$, for example when $\tau_\DM$ is the shortest timescale.
With constant $t_d$ and $\tau$, $\Nrep$ takes the form given above, and every bin has the same number of measurements.
With both $\tau, t_d \propto 1/\nu$, for example ${t_d\simeq\tau\simeq\tau_\DM\simeq1/(\nu v^2)}$ from \cref{eq:tauDM} when the dark matter timescale dominates, the number of repeated measurements scales as ${\Nrep(\nu) \simeq v^4\mathcal{T} \nu / [\pi\ln(\nu_\text{max}/\nu_\text{min})]}$, where the ratio in the log lies in the range $\mathcal{O}(10)$ to $\mathcal{O}(10^3)$.
In this regime, at high frequency a measurement takes less time and the number of repeated measurements increases linearly.
Finally, an intermediate regime having constant $t_d$, but ${\tau\simeq\tau_\DM\propto 1/\nu}$, leads to ${\Nrep(\nu) \simeq v^2\mathcal{T} \nu / (\pi t_d \Delta \nu)}$, also increasing linearly with frequency.
Going from a constant inverse linewidth $t_d$ to one scaling as $1/\nu$ makes the low-frequency bins narrower and more numerous, increases $\nbin$, and decreases $\Tbin$, but does not change the scaling of $\Nrep$, only its normalization.

Thanks to their flux tunability, superconducting fluxonium qubits can be operated in two $\Delta\nu$ modes of operation: a narrow bandwidth mode, with a small number of frequency bins $\nbin$, a longer exposure time per bin $\Tbin$, and a larger number of measurements $\Nrep$, leading to an enhanced signal-over-noise ratio $\Nsig/\sigma_0$, or a wide bandwidth mode, with more bins and less time spent in each of these bins.
Since ${\Nsig/\sigma_0\propto\epsilon^2\sqrt{\Tbin}}$, at fixed live time $\mathcal{T}$ ten times more bins cost $1/4$ decade in depth.

Because the dark photon mass is unknown and no single region of parameter space is preferred (\cref{app:log_area}), we make the choice to use a figure of merit that rewards both the frequency range of a search and its depth in kinetic mixing, and compare fluxonium qubits with other searches.
We take the figure of merit to be the area, on logarithmic axes of kinetic mixing and dark photon mass, of the parameter space that a search probes beyond the limits set by previous experiments~\cite{Chaudhuri:2018rqn, Chaudhuri:2019ntz},
\begin{align}\label{eq:area}
    \mathcal{A} = \int_{x_\text{low}}^{x_\text{high}} \dd{x} \max\left[0,  \log_{10}\epsilon_\text{lim}(x) - \log_{10}\epsilon_c(x) \right] ,
\end{align}
where ${x=\log_{10}(m_\DM/\text{eV})}$ runs over the mass range of the search, $\epsilon_c(x)$ is the smallest kinetic mixing that the search can detect, and $\epsilon_\text{lim}(x)$ is the existing limit, for which we conservatively take the boundary of both the dark and light gray regions in \cref{fig:wide_limits}(a),(b).
For a fluxonium qubit, the window in $x$ is scanned by tuning the external flux.
For example, $\mathcal{A}=0.1$ can correspond to an improvement of one decade in kinetic mixing over $0.1$ decade of mass.

Maximizing $\mathcal{A}$ over the window thus resolves this trade-off and typically favors a wider window than the narrow band of a haloscope. 
We evaluate the maximum $\mathcal{A}$ for over 200 fluxonium-like devices with $n_q=100$ uncorrelated qubits, one year of live time, and $\kappa=1$; \cref{app:log_area} gives details and the comparison with published searches.

In the high-frequency regime, device A from Ref.~\cite{Kou:2016spm} gives the largest optimal area, ${\mathcal{A} \simeq 0.61}$ (\cref{fig:optimization}(a)), for the band \SIrange{1.5}{11}{\giga\hertz} used in \cref{fig:wide_limits}(a).
This window spans many narrow haloscope exclusions rather than a single smooth gap between them, such as \SIrange{7.4}{10}{\giga\hertz}.
For one year of exposure, this area exceeds that newly covered by every haloscope experiment since 2016 and by every search above \SI{1}{\giga\hertz}; only four published searches, all below \SI{1}{\giga\hertz}, cover more.
In the low-frequency regime, the heavy fluxonium of \cref{fig:wide_limits}(b) gives ${\mathcal{A}=0}$, since $\epsilon_\text{lim}$ includes the light gray region; a device designed for \SIrange{20}{30}{\mega\hertz} could reach ${\mathcal{A}\simeq0.04}$ (\cref{app:log_area}).

\subsection{\label{sec:scan_rate}Scan rate and protocol comparison}

\begin{table*}[tt]
    \centering
    \caption{\label{tab:sensitivity_comparison}
    The three blocks identify the mechanism limiting the coherent sensing interval, the dominant background source, and the resulting scan rate scaling and advantage over $n_q$ uncorrelated qubits.
    The same relaxation process can both limit the sensing interval and generate background.
    The scalings hold for $n_q g \ll 1$; at larger $n_q$, the factor $(1-2\peff)^2$ lowers all exponents.
    HF and LF denote the high- and low-frequency regimes, above and below the thermal scale $\omega_T$, respectively.
    The last column uses $n_q=100$.
    }
    \renewcommand{\arraystretch}{1.15}
    \begin{tabular}{c c  l c  c l}
    \toprule
    \multicolumn{2}{c}{\textbf{Sensing}} & \multicolumn{2}{c}{\textbf{Background}} & \multicolumn{2}{c}{\textbf{Scan rate\phantom{aaa}}} \\
    Sensing limit & Condition & Dominant background & Condition & Scaling & \multicolumn{1}{c}{$\SR_\GHZ>n_q\SR_1$?} \\
    \midrule
    \multirow{2}{*}{Transverse coherence\phantom{a}} & \multirow{2}{*}{$T_2\ll\tau_\DM,\ T_1/n_q$}\phantom{a} & Readout & $p_r\gg n_q[g+\tau_\GHZ/(2T_1)]$ & $\propto n_q^4$ & $T_2/T_1 \gtrsim 10^{-5}$, $p_r \gtrsim 10^{-3}$ \\
     &  & Gates or relaxation & $p_r\ll n_q[g+\tau_\GHZ/(2T_1)]$ & $\propto n_q^3$ & $\tau_\DM\lesssim60T_2$ or LF: $T_2/T_1\gtrsim10^{-5}$\hspace{-0.1cm} \\
    \midrule
    \multirow{2}{*}{DM coherence} & \multirow{2}{*}{$\tau_\DM\ll T_2,\ T_1/n_q$}\phantom{a} & Readout & $p_r\gg n_q[g+\tau_\GHZ/(2T_1)]$ & $\propto n_q^4$ & Always \\
     &  & Gates or relaxation & $p_r\ll n_q[g+\tau_\GHZ/(2T_1)]$ & $\propto n_q^3$ & Always \\
    \midrule
    GHZ parity decay & $T_1/n_q\ll T_2,\ \tau_\DM$\phantom{a} & Relaxation & $-$ & $\propto n_q^2$ & HF: $\tau_\DM\lesssim10T_1/n_q$; LF: always \\ \bottomrule
    \end{tabular}
\end{table*}

While the discovery area metric, \cref{eq:area}, is evaluated toward the end of a design pipeline, it is useful to be able to compare different search methods and designs earlier on.
The instantaneous scan rate~(SR) is a metric which quantifies how fast a search can cover a dark matter mass range at a given coupling~\cite{Krauss:1985ub}.
It is defined as ${\SR \equiv \delta \nu / \delta t}$, where ${\delta \nu = 1/(\pi t_d)}$ is the bin width from \cref{eq:bin_width} and ${\delta t = \Nrep \tau}$ is the total time spent in a frequency bin to discover a signal of fixed target amplitude $\eta_\ast$ (\cref{eq:bloch_eta}) at a required significance ${Z = \Nsig/\sigma_0}$.
Here, we evaluate the scan rate for uncorrelated qubits and a GHZ state and determine its scaling with the number of qubits in both the high- and low-frequency regimes.
Our results apply beyond fluxonium qubits and are based on the response functions from \cref{sec:measurement}.

The number of independent measurements per frequency bin needed to reach the significance $Z$ is
\begin{align}
    \Ntry = \frac{Z^2 b(1-b)}{(1 - 2\peff)^2 \Psig^2} ,
\end{align}
with effective error probability ${\peff = p_r}$ for uncorrelated qubits and $\peff^\GHZ$ for a GHZ state.
In the small signal regime, ${\Psig \simeq \eta_\ast^2 \mathcal{S}}$, so ${\Ntry\propto\eta_\ast^{-4}}$ and the scan rate is proportional to the fourth power of the target amplitude, ${\SR \propto \eta_\ast^4}$; the scan rate gains below therefore do not depend on $\eta_\ast$.
For $n_q$ uncorrelated qubits, the total number of measurements in a frequency bin is ${\Ntry = n_q \Nrep}$.
Since the timescales $t_d$ and $\tau$, the signal probability $\Psig$, and the background $b$ are independent of $n_q$, the scan rate scales as ${\SR_{n_q} \propto n_q \eta_\ast^4}$, and the gain by using multiple qubits obeys ${\SR_{n_q} / \SR_1 = n_q}$, as shown in light blue on \cref{fig:wide_limits}(c).
Since both scan rates are evaluated in the same frequency regime, the scan rate gain for uncorrelated qubits does not depend on the frequency itself.

In contrast, for $n_q$ qubits entangled in a GHZ state, ${\Nrep = \Ntry}$ and the scan rate is less transparent, as $\Ntry$, $\Psig^\GHZ$, $t_{d,\GHZ}$, and $\tau_\GHZ$ all depend on the number of qubits.
A GHZ state can lead to a faster scan rate compared to uncorrelated qubits if the $n_q^2$ growth of the GHZ signal outweighs the faster decoherence and the increased backgrounds from gate errors, which also grow with the number of qubits.
Using \cref{eq:population_entangled_response}, the GHZ scan rate is
\begin{align}\label{eq:scan_rate_entangled}
    \SR_\GHZ = \frac{(1-2\peff^\GHZ)^2 \eta_\ast^4 \bar{\mathcal{S}}_\GHZ^2}{\pi Z^2 t_{d,\GHZ} \tau_\GHZ b_\GHZ(1 - b_\GHZ)} ,
\end{align}
and its gain over a single qubit is
\begin{align}\label{eq:SR_GHZ_over_1}
    \frac{\SR_\GHZ}{\SR_1} &= \frac{t_d}{t_{d,\GHZ}} \frac{\tau_\text{L/H}}{\tau_\GHZ} \frac{\bar{\mathcal{S}}_\GHZ^2}{\mathcal{S}_\text{L/H}^2} \frac{(1-2 \peff^\GHZ)^2 }{(1-2p_r)^2} \nonumber \\
    &\times\frac{b (1-b)}{b_\GHZ (1 - b_\GHZ)} .
\end{align}
The scaling regimes of the scan rate gain $\SR_\GHZ/\SR_1$ are set by the shortest of $\tau_\DM$, $T_2$ and $T_1/n_q$, which fixes the bin width $t_{d,\GHZ}$ and the measurement time $\tau_\GHZ$.
They are presented in \cref{tab:sensitivity_comparison}.

While the GHZ scan rate is independent of frequency for ${n_q\gg1}$, where the last term in \cref{eq:Pbkg_entangled} is negligible, the uncorrelated scan rate is not.
The scan rate gain, $\SR_\GHZ/\SR_1$, then depends on the frequency regime due to the response and timescale of the single qubit.
For the same hierarchy of timescales $T_1, T_2, \tau_\DM$, the difference between the low- and high-frequency regimes is
\begin{align}\label{eq:SR_ratio}
    \frac{\SR_1^{\omega_0 \gg \omega_T}}{\SR_1^{\omega_0 \ll \omega_T}} = \frac{\mathcal{S}_\text{H}^2(\tau_\text{H})}{\mathcal{S}_\text{L}^2(\tau_\text{L})} \frac{\tau_\text{L}}{\tau_\text{H}} \frac{b_\text{L}(\tau_L) [1 - b_\text{L}(\tau_L)]}{p_r (1 - p_r)} .
\end{align}

The first two sensing limits in \cref{tab:sensitivity_comparison} are dominated by the transverse coherence $T_2$ or the dark matter timescale $\tau_\DM$.
If the dominant background is the readout error, the scan rate scales with number of qubits as $\SR_\GHZ \propto n_q^4$.
This exceeds the Heisenberg scaling~\cite{Demkowicz-Dobrzanski:2012dnq}, which corresponds to ${\SR\propto n_q^2}$ without background, only because the search is background limited: for ${\Psig\ll b}$, ${\SR\propto\Psig^2/b}$, which lies below the background-free value ${\SR\propto\Psig}$ by the factor ${\Psig/b\propto n_q^2}$, so the $n_q^4$ growth approaches the Heisenberg scaling from below.
Let $g = p_{1op} + 2 p_{2op}$ be the total gate error from single- and two-qubit gates, and $\sim n_q g$ be the total error from gate operations.
For current gate errors, ${n_qg\geq2g\simeq3\times10^{-3}}$ exceeds ${p_r=10^{-3}}$ already at ${n_q=2}$, in both frequency regimes.
Unlike Ref.~\cite{Bodas:2025vff}, this regime is therefore absent for any GHZ state ($n_q \geq 2$).
If instead its dominant background is from gate errors or relaxation, since these terms scale with the number of qubits, the scan rate loses one power of $n_q$, leading to a scan rate $\SR_\GHZ \propto n_q^3$.\footnote{This scaling is particularly evident when $\tau_\DM$ is the shortest timescale, such that the response factors are ${\bar{\mathcal{S}}_\GHZ \simeq (n_q t)^2/2}$ for a GHZ state and ${\mathcal{S}_\text{L/H} \simeq t^2}$ for uncorrelated qubits, ${b_\text{L/H} \simeq p_r}$, ${b_\GHZ \simeq \peff \simeq n_q g}$, such that \cref{eq:SR_GHZ_over_1} becomes ${\SR_\GHZ/\SR_1 \simeq n_q^3 p_r / (4 g)}$.}
When the dark matter coherence time defines the relevant timescale (for both a GHZ state and uncorrelated qubits), the GHZ state shows an advantage over ${n_q = 100}$ uncorrelated qubits, independently of the frequency regime since ${\mathcal{S}_\text{H} = \mathcal{S}_\text{L}}$ and ${b_\text{L}(t) \simeq p_r}$, as shown in black in \cref{fig:wide_limits}(c).
This regime provides an enhanced scan rate compared to the same number of uncorrelated qubits for ${n_q \gtrsim 3}$ qubits.
Alternatively, if $T_2$ is the shortest timescale, the GHZ advantage exists for $\tau_\DM \lesssim 60 T_2$ for both frequency regimes, presented in \cref{fig:wide_limits}(c) in blue and orange for ${\tau_\DM = 30 T_2}$ and ${T_2/T_1=3\times10^{-4}}$.
For larger $\tau_\DM/T_2$, a single qubit keeps accumulating signal incoherently, ${\Psig\propto\eta_\ast^2T_2t}$, up to ${t=\tau_\DM}$, so $\SR_1$ grows with $\tau_\DM$, whereas the GHZ state stops at ${\tau_\GHZ\approx2T_2}$.
The GHZ state then wins only if the background of the single qubit also grows with $t$, as the thermal background does at low frequency.
The two curves are parallel, with vertical gap given by the ratio of backgrounds between the two regimes \cref{eq:SR_ratio}, giving a factor of approximately five for $T_2 / T_1 \simeq 3 \times 10^{-4}$.
At low frequency, the GHZ advantage can also be reached for a large enough ratio $T_2/T_1$.

The second regime's timescale in \cref{tab:sensitivity_comparison} is dominated by $T_1/n_q$.
The dominant background is relaxation; however, the approximation ${(1 - e^{-n_q \tau_\GHZ/T_1})/2 \simeq n_q \tau_\GHZ/(2T_1)}$ breaks down for ${\tau_\GHZ \sim T_1/n_q}$.
The scan rate scaling is ${\SR_\GHZ \propto n_q^2}$, shown in dark blue and dark orange in \cref{fig:wide_limits}(c) for the high- and low-frequency regimes, respectively.
At low frequency and ${n_q = 100}$ qubits, the GHZ state always exceeds the uncorrelated qubits, while at high frequency, it requires the dark matter coherence time to not be too long, ${\tau_\DM \lesssim 10 T_1/n_q}$.
In the figure, the $T_1/n_q$ regime is shown for $T_1 = T_2$ and a large $\tau_\DM$, such that the GHZ state does not show an advantage at high frequency.
This regime shows a larger discrepancy between the frequency regimes, with a vertical gap of approximately $10^3$.
In the low-frequency regime with ${T_1 = T_2}$, due to ${\bar{\mathcal{S}}_\GHZ(t) = \mathcal{S}_L(n_q t)}$, the scan rate gain becomes particularly simple: $\SR_\GHZ/\SR_1 \simeq (1 - 2\peff^\GHZ)^2/(1 - 2 p_r)^2 n_q^2/4$, and for $n_q = 2$, this gives $\sim 0.99$.
For ${n_q=2}$, the $n_q^2$ gain from the faster GHZ clock is exactly canceled by the dark matter phase average of the GHZ signal coming from $\ev*{\sin^2\alpha}$.

The scan rate gain stops growing when the accumulated gate error drives ${1 - 2\peff \to 0}$, which occurs for a few hundred qubits, a regime that did not appear in Ref.~\cite{Bodas:2025vff}.
The $T_1/n_q$-dominated regime, shown in \cref{fig:wide_limits}(c)'s dark blue and dark orange lines, already presents a smaller scan rate gain near $n_q \simeq 100$.

Finally, we note that our GHZ scan rate may be unreliable for $n_q \sim \mathcal{O}(1)$ since the response we obtained is valid for $n_q \gg 1$ (\cref{eq:population_entangled_response}).
Within this approximation, the GHZ gain $\SR_\GHZ/\SR_1$ starts below the gain ${\SR_{n_q}/\SR_1=n_q}$ of uncorrelated qubits at small $n_q$ and must grow faster than $n_q$ to overtake it.
For example, when $\tau_\DM$ is the shortest timescale, the GHZ gain ${n_q^3p_r/(4g)}$ exceeds $n_q$ only for ${n_q^2>4g/p_r\simeq6.5}$: the phase average costs a factor of four, and gate errors raise the GHZ background above the readout error already at ${n_q=2}$.
With the readout-dominated background of Ref.~\cite{Bodas:2025vff}, the same estimate gives ${n_q^4/4}$, which exceeds $n_q$ already at ${n_q=2}$.

\section{\label{sec:summary}Summary}

For two-level sensors subject to independent Markovian noise and described by Bloch equations with finite relaxation time $T_1$, decoherence time $T_2$, equilibrium polarization $\zeq$, and a weak transverse drive of unknown phase (\cref{eq:bloch_eta}), we obtained general expressions for the population response as a function of time for both uncorrelated qubits (\cref{eq:population_high_frequency,eq:population_low_frequency}) and qubits entangled in a GHZ state (\cref{eq:population_entangled_response}).
Including readout and gate errors, we determined the optimal interrogation time for uncorrelated qubits dominated by readout noise (high-frequency regime, \cref{eq:population_high_time}) and by thermal noise (low-frequency regime, \cref{eq:population_low_time}), and for a GHZ state (\cref{eq:tstar_entangled}).
Provided that the dark matter coherence is maintained during the measurement, the optimal interrogation time is of order $T_1$ at high frequency, even for ${T_2\ll T_1}$, while at low frequency and for ${T_2\ll T_1}$, it lies between $\sqrt{2T_1T_2}$ and $T_1$, which is still much longer than $T_2$.
For a GHZ state with $n_q$ qubits, we determined that the interrogation time is of order ${\min(T_1/n_q, T_2)}$, without a $T_2/n_q$ suppression: the parity readout is insensitive to dephasing, so dephasing acts only on the two qubits that carry the signal, whereas relaxation acts on all $n_q$ qubits.
We found that a GHZ state is robust against differences between devices (its normalized response at the optimal time is largely insensitive to the ratio $T_2/T_1$) and frequencies (it is largely insensitive to the thermal population $[1+\zeq]/2$, so its advantage is largest in the thermal regime).

We applied the realistic response and interrogation time to the search for dark photon dark matter, which acts on the qubit as a weak electric field oscillating at the dark photon mass.
To our knowledge, fluxonium qubits, a class of highly tunable qubits, have not yet been explored for any dark matter search, despite their wide tuning range, with transition frequencies down to about \SI{2}{\mega\hertz}, and their long coherence time.
Also, their high-fidelity single- and two-qubit gates and widely tunable matrix elements make the fluxonium qubit a natural choice to probe dark photon dark matter.
A single qubit operated over a year in a centimeter-scale cavity shows potential to constrain dark matter, and we also presented the case for a hundred uncorrelated and GHZ-entangled qubits.
Our signal-to-noise estimate is more realistic than previous works with superconducting transmon qubits~\cite{Chen:2022quj, Chen:2023swh, Chen:2024aya}, for example through the inclusion of relaxation and dephasing as well as the optimization of the interrogation time.
With 100 qubits, the light fluxonium of Ref.~\cite{Kou:2016spm} could probe new parameter space over more than half of the band \SIrange{1.5}{11}{\giga\hertz}.
Furthermore, we showed that, in an enclosure that does not screen the field, a search with the heavy fluxonium qubit from Ref.~\cite{Zhang:2020nrk} could be the first laboratory search to probe the gap at \SIrange{20}{30}{\mega\hertz}, which is so far constrained only by resonant conversion in the early universe.
This exemplifies that superconducting qubits can search for dark photons even if they are deep in the thermal regime, $\omega_0 \ll \omega_T$ (a ``thermal photon fog'').

We adapted the discovery area of Refs.~\cite{Chaudhuri:2018rqn, Chaudhuri:2019ntz}, given by \cref{eq:area}, to characterize and compare the potential of existing and future dark photon experiments to probe new parameter space, pointing out that this could be used to optimize future designs.
As a test, we applied this metric to a database cataloging over 200 measured superconducting fluxonium qubits, among which the light fluxonium of Ref.~\cite{Kou:2016spm} gives the largest area.
For one year of exposure, 100 qubits of this design would cover more new parameter space than every haloscope experiment since 2016 and every search above \SI{1}{\giga\hertz}.

We also compared how the scan rate scales with the number of qubits for uncorrelated qubits and a GHZ state.
We considered interrogation times limited by the dark matter coherence, relaxation, or decoherence.
We laid out conditions under which a GHZ state presents an advantage over uncorrelated qubits.

Finally, while this work has focused on dark photon dark matter, other dark matter candidates, such as axions, could be constrained using fluxonium qubits.
These particles can lie in the same mass range as dark photons, but require the application of a strong external magnetic field for them to induce a small electric field in a device.
This idea was proposed for transmon qubits~\cite{Chen:2024aya}.
However, there appear to be additional effects to model when placing superconducting devices in an in-plane magnetic field, as the field increases the dephasing and dielectric loss rates of a device tuned away from half flux~\cite{Gunzler:2025spt, Ateshian:2025bbt}.
An alternative, explored in Ref.~\cite{Moretti:2024xel}, places the superconducting qubit away from the high magnetic field cavity.

\section*{Acknowledgements}

We thank Hajime Fukuda, Zach Bogorad, and Roni Harnik for helpful discussions.
This work made use of resources provided by SubMIT at MIT Physics~\cite{Acosta:2025kgk}.
We acknowledge the use of AI tools to automatize parts of the calculation; all AI content has been reviewed by the authors.
S.C. is supported by the Simons Foundation through Investigator grant 929241.
S.C. is supported by the U.S. Department of Energy, Office of Science, National Quantum Information Science Research Centers, Co-design Center for Quantum Advantage (C2QA) under Contract No.~DE-SC0012704 (Subaward No.~390034).
M.M. is supported by the U.S. Department of Energy, Office of Science, Office of High Energy Physics of U.S. Department of Energy under grant Contract Number DE-SC0012567, by the Simons Foundation (Grant Number~929255), and by SubMIT at MIT Physics.

\appendix
\crefalias{section}{appendix}
\crefalias{subsection}{subappendix}
\crefalias{subsubsection}{subsubappendix}

\section{\label{app:Bfield}Signal induced by a magnetic field}

We compare qubit excitation by the magnetic field generated by dark photon dark matter with the electric drive in \cref{eq:delH_E}.
\Cref{eq:DP_current_coupling} implies that Cooper pairs respond to the vector potential $\vec A+\epsilon\vec X$, so their phase around the loop depends on the flux of the effective magnetic field $\vec B_\mathrm{eff}=\nabla\times(\vec A+\epsilon\vec X)$.
This field includes both the direct dark photon contribution and the ordinary magnetic field produced by the shield response.
An oscillating component can excite fluxonium by threading the loop formed by the small Josephson junction and the shunting Josephson junction array.

For a loop of area $S$, the resulting reduced flux perturbation is
\begin{align}\label{eq:magnetic_flux_signal}
    \delta\phi_\ext(t)&=\frac{2\pi S B_\perp}{\Phi_0}\sin(\omega_\DM t+\alpha_B) ,
\end{align}
where $B_\perp$ is the amplitude of the effective magnetic field normal to the loop, averaged over its area, and $\alpha_B$ is its phase.
The static flux $\phi_\ext$ fixes the qubit spectrum, while the oscillating perturbation enters the inductive energy as $E_L[\hat\phi+\delta\phi_\ext(t)]^2/2$.
The linear drive is
\begin{align}\label{eq:magnetic_drive}
    \Delta\hat{\mathcal H}_B(t)&=E_L\delta\phi_\ext(t)\hat\phi .
\end{align}

For weak resonant drives applied separately, the magnetic and electric excitation probabilities have the same time dependence, and their ratio is set by the squared transition matrix elements.
Using $\Phi_0=\pi/e$ and \cref{eq:delH_E}, we obtain
\begin{align}\label{eq:magnetic_electric_ratio}
    \frac{\Psig^{(B)}(t)}{\Psig^{(E)}(t)}
    &=\left(\frac{E_L S}{d}\right)^2
    \left|\frac{\mel{1}{\hat\phi}{0}}{\mel{1}{\hat n}{0}}\right|^2
    \left|\frac{B_\perp}{E_x}\right|^2 \nonumber \\
    &=\left(\frac{8E_C E_L S}{\omega_0 d}\right)^2
    \left|\frac{B_\perp}{E_x}\right|^2 .
\end{align}
The second line follows from \cref{eq:charge_flux_matrix_elements}.
For sample F of Ref.~\cite{Nguyen:2018den}, with $(E_J/h,E_C/h,E_L/h)=(3.4,0.8,0.41)\,\si{\giga\hertz}$ at half flux, numerical diagonalization gives $\omega_0\simeq(2\pi)\times \SI{0.17}{\giga\hertz}$ and
\begin{align}\label{eq:magnetic_electric_benchmark}
    \frac{\Psig^{(B)}}{\Psig^{(E)}}&\simeq 
    10^{-7}
    \left|\frac{B_\perp}{E_x}\right|^2
    \left(\frac{S}{\SI{100}{\square\micro\metre}}\right)^2 
    \left(\frac{\SI{100}{\micro\metre}}{d}\right)^2 .
\end{align}
The small loop area thus suppresses magnetic excitation when $|B_\perp|$ and $|E_x|$ are comparable.

The fields in this comparison include the response of the conducting shield.
In the spatially uniform dark matter approximation, characteristic field amplitudes in a cylindrical shield satisfy $B/E=\mathcal{O}(1)$ for $\omega_\DM R\sim1$, whereas $B/E\sim 1/(\omega_\DM R)$ for $\omega_\DM R\ll1$, away from field nodes~\cite{Chaudhuri:2014dla}.
For the axial polarization modeled in \cref{sec:DP_shield}, the induced magnetic field is azimuthal and vanishes on the cylinder axis.
For a pointlike on-axis qubit, this justifies the approximation used in \cref{sec:DP_drive}, which includes only the capacitive electric coupling for this axial polarization.

A loop placed off axis and oriented to intercept the azimuthal magnetic field can instead exploit magnetic excitation at low frequencies.
In this regime, the magnetic field is less suppressed by the shield than the electric field, while the matrix-element ratio $|\mel{1}{\hat\phi}{0}/\mel{1}{\hat n}{0}|=8E_C/\omega_0$ grows as the transition frequency decreases.
Together, these effects can make the magnetic response larger than the capacitive response, providing a complementary approach to low-frequency fluxonium searches.

\section{\label{app:population_response}Signal response and interrogation time}

We derive the signal responses and optimal interrogation times for the uncorrelated and GHZ protocols used in \cref{sec:measurement}.
We first solve the resonant single-qubit evolution, use it to obtain the population and parity responses, and then extend both protocols to finite detuning in \cref{app:population_detuning}.
For a weak drive, we use $\Psig\simeq\eta^2\mathcal S$ as defined in \cref{eq:population_weak_signal}.
We maximize $\mathcal J=\mathcal S^2/[t\,b(1-b)]$, defined in \cref{eq:population_count_objective}, at fixed observing time, assuming many background counts and a signal small compared with the background.
Here $b=\peff+(1-2\peff)\Pbkg$ is the observed background probability in \cref{eq:population_background}, including effective readout and control errors with probability $\peff$.
The optimal times $t_\ast$ derived below exclude the dark matter coherence cutoff.
In the limiting cases analyzed below, $\mathcal J(t)$ increases up to $t_\ast$, so imposing $t\leq\tau_\DM$ gives the sensing time $\tau=\min(t_\ast,\tau_\DM)$ defined in \cref{eq:population_sensing_time}.

\subsection{\label{app:population_general}General resonant solution}

For dark matter searches, we prepare each qubit in the ground state, with initial Bloch components
\begin{align}
    x(0)=y(0)&=0 , \\
    z(0)&=-1 .
\end{align}
We solve the Bloch equations \cref{eq:bloch_eta} on resonance, $\omega_0=m_\DM$, at arbitrary $\alpha$.
To also determine the local channel used in \cref{app:population_entangled}, we retain arbitrary initial Bloch components in the exact solution below.
We define the complex transverse component $u(t)=e^{-i\alpha}[x(t)+iy(t)]$, so that $\operatorname{Re}u=x\cos\alpha+y\sin\alpha$.
This gives
\begin{align}\label{eq:bloch_eta_reduced}
    \dot u&=-u/T_2-2\eta z , \nonumber \\
    \dot z&=-(z-\zeq)/T_1+2\eta\operatorname{Re}u .
\end{align}
The imaginary part decays as $\operatorname{Im}u(t)=\operatorname{Im}u(0)e^{-t/T_2}$.
For the ground state, $u(0)=0$ and $z(0)=-1$ are independent of $\alpha$, and $u(t)$ remains real on resonance.
The original transverse components then follow from $x(t)=u(t)\cos\alpha$ and $y(t)=u(t)\sin\alpha$.

Define the two decay times and an auxiliary quantity $D$ by
\begin{align}\label{eq:population_decay_times}
    \frac{1}{T_\pm}&\equiv\frac{T_1+T_2\pm D}{2T_1T_2} , \\
    D&\equiv\sqrt{(T_1-T_2)^2-16\eta^2T_1^2T_2^2} .
\end{align}
For general $\zeq$, the stationary solution is
\begin{align}\label{eq:population_stationary}
    z_{\rm s}&=\frac{\zeq}{1+4\eta^2T_1T_2} , \\
    u_{\rm s}&=-2\eta T_2z_{\rm s} .
\end{align}
The exact population evolution for arbitrary initial components is
\begin{align}\label{eq:population_exact_z}
    z(t)&=z_{\rm s}+C_+e^{-t/T_+}+C_-e^{-t/T_-} , \\
    C_\pm&=\frac{A}{2}\mp\frac{T_1T_2}{D}B , \\
    A&=z(0)-z_{\rm s} , \\
    B&=-\frac{z(0)-\zeq}{T_1}+2\eta\operatorname{Re}u(0)
        +\frac{A}{2}\left(\frac1{T_1}+\frac1{T_2}\right) .
\end{align}
The real transverse component is $\operatorname{Re}u(t)=[\dot z(t)+(z(t)-\zeq)/T_1]/(2\eta)$ for $\eta\neq0$; together with the decaying imaginary part, this determines $u(t)$.
These expressions also describe damped oscillations when $D$ is imaginary.

We now specialize to the ground-state initial conditions above.
At zero drive, the solution recovers the thermal background in \cref{eq:thermal_background}.
In the weak-drive regime $\eta^2T_1T_2\ll1$, we write $u(t)=\eta u^{(1)}(t)+\mathcal O(\eta^3)$ and retain $z(t)$ through $\mathcal{O}(\eta^2)$.
For $T_1\neq T_2$, defining $\delta_\Gamma=T_2^{-1}-T_1^{-1}$ gives
\begin{align}
    u(t)&\simeq-2\eta T_2\zeq\left(1-e^{-t/T_2}\right) \nonumber \\
    &\quad+\frac{2\eta(1+\zeq)}{\delta_\Gamma}
    \left(e^{-t/T_1}-e^{-t/T_2}\right) .
\end{align}
For $T_1=T_2\equiv T_{\rm dec}$,
\begin{align}
    u(t)&\simeq-2\eta T_{\rm dec}\zeq\left(1-e^{-t/T_{\rm dec}}\right) \nonumber \\
    &\quad+2\eta(1+\zeq)t e^{-t/T_{\rm dec}} .
\end{align}
The population component through $\mathcal{O}(\eta^2)$ is then
\begin{align}\label{eq:population_general_weak}
    z(t)&\simeq\zeq-(1+\zeq)e^{-t/T_1}+2\eta^2\mathcal S(t) , \\
    \mathcal S(t)&=\int_0^t ds\,e^{-(t-s)/T_1}u^{(1)}(s) . \label{eq:population_response_integral}
\end{align}
For fixed $T_1$ and $T_2$, the response is linear in $\zeq$, so ${\mathcal S=-\zeq\,\mathcal S_{\rm H}+(1+\zeq)\mathcal S_{\rm L}}$.
Here $\mathcal S_{\rm H}$ and $\mathcal S_{\rm L}$ denote the ${\zeq=-1}$ and ${\zeq=0}$ responses defined in \cref{eq:population_high_response_integral,eq:population_low_response_integral}, respectively.

For $t\ll\min(T_1,T_2)$, the response coefficient obeys $\mathcal S\simeq t^2$ for any $\zeq$.
For uncorrelated qubits with readout error probability $p_r$ as in \cref{sec:independent}, the observed background is $b(t)\simeq p_r+(1-2p_r)\Gamma_\uparrow t$, so the count objective becomes
\begin{align}\label{eq:population_short_time_objective}
    \mathcal J(t)&\simeq
    \frac{t^3}{p_r(1-p_r)+(1-2p_r)^2\Gamma_\uparrow t} .
\end{align}
The objective grows as $t^3$ when readout errors dominate the background variance, and as $t^2$ when thermal excitation dominates.
A crossover between these powers occurs within this regime only if thermal excitation becomes dominant before $t\sim\min(T_1,T_2)$.

For the light and heavy fluxonium searches considered here, we use the high- and low-frequency limits analyzed below.
We leave optimization at intermediate frequencies to future work.

\subsection{\label{app:population_high}Optimal interrogation time in the high-frequency limit}

For $\omega_0\gg k_BT_{\rm phys}$, we neglect thermal excitation and set $\Gamma_\uparrow=0$, giving $\zeq=-1$.
The weak-drive transverse solution and the population response from \cref{eq:population_response_integral} are
\begin{align}\label{eq:population_high_bloch}
    u(t)&\simeq2\eta T_2\left(1-e^{-t/T_2}\right) , \\
    \mathcal S_{\rm H}(t)&=2T_2\int_0^t ds\,e^{-(t-s)/T_1}\left(1-e^{-s/T_2}\right) . \label{eq:population_high_response_integral}
\end{align}
The population is $z(t)\simeq-1+2\eta^2\mathcal S_{\rm H}(t)$, so $\Ptot=\Psig\simeq\eta^2\mathcal S_{\rm H}$.
These expressions start from $u(0)=0$ and $z(0)=-1$ and approach $u(\infty)\simeq2\eta T_2$ and $z(\infty)\simeq-1+4\eta^2T_1T_2$, where the drive and relaxation balance.

The background probability is $b_\text{H}(t)=p_r$ throughout this limit.
The objective is therefore
\begin{align}\label{eq:population_high_objective}
    \mathcal J_{\rm H}(t)&=
    \frac{\mathcal S_{\rm H}(t)^2}{t\,p_r(1-p_r)} .
\end{align}
The constant background gives the short time growth $\mathcal J_{\rm H}\propto t^3$ described in \cref{eq:population_short_time_objective}.
At the maximum, $2t\,\partial_t\mathcal S_{\rm H}(t)=\mathcal S_{\rm H}(t)$.
Evaluating the response integral and solving this condition give the response and optimal times summarized in \cref{eq:population_high_frequency,eq:population_high_time}.
In particular, the optimal interrogation time remains of order $T_1$ even when $T_2$ is much shorter.

\subsection{\label{app:population_low}Optimal interrogation time in the low-frequency limit}

For $\omega_0\ll k_BT_{\rm phys}$, we set the thermal excitation and de-excitation rates to be equal, $\Gamma_\uparrow=\Gamma_\downarrow$, so $\zeq=0$.
Inserting in \cref{eq:population_exact_z} gives
\begin{align}\label{eq:population_low_bloch}
    u(t)&=\frac{2\eta T_1T_2}{D}\left(e^{-t/T_-}-e^{-t/T_+}\right) , \\
    z(t)&=\left[-\frac12+\frac{T_1-T_2}{2D}\right]e^{-t/T_+} \nonumber \\
    &\quad+\left[-\frac12-\frac{T_1-T_2}{2D}\right]e^{-t/T_-} . 
\end{align}
The qubit starts in the ground state and approaches the maximally mixed state, with $u(\infty)=z(\infty)=0$.
Since $\Pbkg=(1-e^{-t/T_1})/2$, the signal excess is $\Psig=[z(t)+e^{-t/T_1}]/2\simeq\eta^2\mathcal S_{\rm L}$.
Using \cref{eq:population_response_integral} gives
\begin{align}\label{eq:population_low_response_integral}
    \mathcal S_{\rm L}(t)&=\frac{2}{\delta_\Gamma}\int_0^t ds\,e^{-(t-s)/T_1}
    \left(e^{-s/T_1}-e^{-s/T_2}\right) .
\end{align}
Its continuous limit at $T_1=T_2$ is $\mathcal S_{\rm L}(t)=t^2e^{-t/T_1}$.
Both the driven and undriven populations approach $1/2$, so the signal excess vanishes at long times.

Thermal excitation contributes to the background even when readout errors are negligible.
The observed background and count objective are
\begin{align}
    b_\text{L}(t)&=\frac{1-(1-2p_r)e^{-t/T_1}}{2} , \\
    \mathcal J_{\rm L}(t)&=
    \frac{4\mathcal S_{\rm L}(t)^2}{t\left[1-(1-2p_r)^2e^{-2t/T_1}\right]} .
\end{align}
The short time behavior follows \cref{eq:population_short_time_objective} with $\Gamma_\uparrow=1/(2T_1)$.

For ${T_1\gg T_2}$, the optimum depends on the readout error relative to $T_2/T_1$.
The response continues to grow as $\mathcal S_{\rm L}\simeq2T_2t$ for $T_2\ll t\ll T_1$.
For ${p_r\ll T_2/T_1}$, the thermal background also grows linearly in this interval, so the objective approaches a plateau:
\begin{align}\label{eq:population_low_asymptotic}
    \mathcal J_{\rm L}(t)&\simeq
    8T_1T_2^2\left(1-\frac{2T_2}{t}-\frac{t}{T_1}\right) .
\end{align}
The two time-dependent corrections balance at the maximum, $t_\ast\simeq\sqrt{2T_1T_2}$.
For $T_2/T_1\ll p_r\ll1$, readout errors favor longer interrogations to reduce the number of readouts at fixed total exposure.
The objective is then approximated by
\begin{align}\label{eq:population_low_readout_asymptotic}
    \mathcal J_{\rm L}(t)&\simeq
    \frac{16T_2^2t}{e^{2t/T_1}-(1-2p_r)^2} .
\end{align}
Maximizing this expression gives $t_\ast\simeq\sqrt{2p_r}\,T_1$, with population relaxation limiting the benefit of longer interrogation.
The maximum is broad near the crossover $p_r\sim T_2/T_1$.

For equal relaxation times, $T_1=T_2\equiv T_{\rm dec}$, maximizing the objective gives $t_\ast\simeq1.4\,T_{\rm dec}$ for $p_r\lesssim\SI{10}{\percent}$.
The optimal interrogation time is therefore of order $T_1$ for comparable relaxation times, but can be much shorter when $T_1\gg T_2$ and $p_r\ll1$.
Evaluating the response integral and combining these limits give the response and interpolation summarized in \cref{eq:population_low_frequency,eq:population_low_time}.

\subsection{\label{app:population_entangled}Optimal interrogation time for entangled qubits}

We derive the exact background and leading $n_q^2$ signal response for maximally entangled qubits in the GHZ state defined in \cref{eq:ghz_state}.
The qubits have identical parameters and independent local noise as in \cref{sec:open_system}, and evolve under the dark matter drive \cref{eq:DP_RWA} with a common phase $\alpha$.
For the signal, we assume $n_q\gg1$ and $n_q\abs{\eta}t\ll1$.
We use the parity readout relation $\Ptot^\GHZ=(1-\expval*{\hat\Pi}_t)/2$ defined in \cref{eq:entangled_parity_readout}.
Following \cref{eq:entangled_channel_parity}, we evaluate the parity as the initial GHZ expectation of $\hat A(t)^{\otimes n_q}$, where $\hat A(t)=\mathcal E_t^\dagger(-\hat\sigma_z)$ for the channel defined in \cref{eq:single_qubit_channel}.

For a general initial state with arbitrary Bloch components, solving \cref{eq:bloch_eta_reduced} perturbatively in $\eta$ gives
\begin{align*}
    z(t)&=\zeq+[z(0)-\zeq]e^{-t/T_1} \\
    &\quad+2\eta K(t)\operatorname{Re}u(0)+\mathcal O(\eta^2) .
\end{align*}
At this order, $u(s)=u(0)e^{-s/T_2}+\mathcal O(\eta)$, so the response kernel is
\begin{align}\label{eq:entangled_response_kernel}
    K(t)&=\int_0^t ds\,e^{-(t-s)/T_1}e^{-s/T_2} \nonumber \\
    &=\frac{e^{-t/T_1}-e^{-t/T_2}}{\delta_\Gamma} ,
\end{align}
where $\delta_\Gamma=T_2^{-1}-T_1^{-1}$.
The integral gives $K(t)=t e^{-t/T_1}$ at $T_1=T_2$.
Since $\Tr\big[\hat A(t)\rho_I(0)\big]=-z(t)$ for every initial state, the corresponding local operator is
\begin{align}\label{eq:entangled_local_operator}
    \hat A(t)&=-\zeq(1-e^{-t/T_1})\bm1-e^{-t/T_1}\hat\sigma_z \nonumber \\
    &\quad-2\eta K(t)
        \left(\cos\alpha\,\hat\sigma_x+\sin\alpha\,\hat\sigma_y\right)
        \nonumber \\
    &\quad+\mathcal O(\eta^2) .
\end{align}
The undriven terms reproduce \cref{eq:bloch_noise_solution}.

At zero drive, only the identity and longitudinal terms in \cref{eq:entangled_local_operator} remain.
Since $(-\hat\sigma_z)\ket{\pm}=\ket{\mp}$, only products containing the identity on every qubit or the longitudinal operator on every qubit have nonzero GHZ expectation values:
\begin{align}\label{eq:entangled_background_parity}
    \eval*{\expval*{\hat\Pi}_t}_{\eta=0}
    &=e^{-n_qt/T_1}
        +(-\zeq)^{n_q}(1-e^{-t/T_1})^{n_q} .
\end{align}
The parity readout relation then fixes the zero-drive background exactly.
For $n_q\gg1$ and $t\lesssim T_1/n_q$, the polarization-dependent term is suppressed by $(1-e^{-t/T_1})^{n_q}\leq(t/T_1)^{n_q}$ and is negligible relative to the first term, $e^{-n_qt/T_1}$.

In the product $\hat A(t)^{\otimes n_q}$, the $n_q^2$ term comes from choosing the linear $\hat\sigma_y$ term in \cref{eq:entangled_local_operator} on two distinct qubits and $-e^{-t/T_1}\hat\sigma_z$ on all the others.
For each pair $j\ne k$, the initial GHZ state satisfies
\begin{align}
    \mel{\GHZ_+}{\hat\sigma_y^{(j)}\hat\sigma_y^{(k)}
        \prod_{\ell\ne j,k}(-\hat\sigma_z^{(\ell)})}{\GHZ_+}
    &=-1 .
\end{align}
Summing over $\binom{n_q}{2}$ pairs and converting parity to excitation probability gives
\begin{align}\label{eq:entangled_response_pairs}
    \mathcal S_\GHZ(t)
    &\simeq n_q^2\sin^2\alpha\,e^{-(n_q-2)t/T_1}K^2(t) +\mathcal O(n_q) .
\end{align}
Mixed initial $x,y$ correlations vanish.
The contribution from two initial $x$ components requires the identity term on the other $n_q-2$ qubits and carries the factor $[-\zeq(1-e^{-t/T_1})]^{n_q-2}$, which is exponentially small in $n_q$ for $t\lesssim T_1/n_q$.
This implies that the leading collective response is independent of the equilibrium polarization $\zeq$ at fixed $T_1$ and $T_2$.
Two drive insertions on the same qubit have only $n_q$ possible locations and thus give sub-leading contributions.
The short time expansion of the leading $n_q^2$ contribution in \cref{eq:entangled_response_pairs} is
\begin{align}\label{eq:entangled_response_short_interrogation}
    \mathcal S_\GHZ(t)
    &\simeq n_q^2\sin^2\alpha\left[t^2+\mathcal O(t^3)\right] .
\end{align}
This uses ${e^{-(n_q-2)t/T_1}\simeq1}$ and ${K(t)\simeq t}$, valid for ${t\ll T_1/n_q}$ and ${t\ll\min(T_1,T_2)}$, respectively.
Therefore, the $n_q^2t^2$ growth ends at $t\sim\min(T_1/n_q,T_2)$.

To evaluate the count objective for a uniformly distributed signal phase, we use $\overline{\mathcal S}_\GHZ(t)$, obtained by replacing $\sin^2\alpha$ with $1/2$ in \cref{eq:entangled_response_pairs}.
Neglecting the polarization-dependent term in \cref{eq:entangled_background_parity} as above and using $\peff^\GHZ$ from \cref{eq:entangled_effective_error}, we obtain the observed background and count objective
\begin{align}
        b_\GHZ(t)&\simeq
        \frac{1-(1-2\peff^\GHZ)e^{-n_qt/T_1}}{2} , \\
    \overline{\mathcal J}_\GHZ(t)&\simeq
        \frac{4[\overline{\mathcal S}_\GHZ(t)]^2}
        {t\left[1-(1-2\peff^\GHZ)^2e^{-2n_qt/T_1}\right]} . \label{eq:entangled_count_objective}
\end{align}
As in the uncorrelated protocol, $\overline{\mathcal J}_\GHZ(t)\propto t^3$ at sufficiently short times, when the background is dominated by readout and gate errors.

For $\peff^\GHZ\ll1$, maximizing \cref{eq:entangled_count_objective} gives an optimum of order $\min(T_1/n_q,T_2)$.
Relaxation of the initially excited GHZ components limits the sensing time even in the high-frequency regime.
For $T_2\ll t\ll T_1/n_q$, the entangled response in \cref{eq:entangled_response_pairs} saturates, whereas the uncorrelated low-frequency response in \cref{app:population_low} continues to grow linearly.
The background, signal response, and limiting optimal times obtained above are summarized in \cref{eq:Pbkg_entangled,eq:population_entangled_response,eq:tstar_entangled}.

\subsection{\label{app:population_detuning}Detuning and bandwidth}

We consider a constant detuning $\delta=m_\DM-\omega_0$ with $\abs{\delta}\ll\omega_0$, holding $\eta,T_1,T_2,\zeq$ fixed and comparing signals at the same sensing time $t\leq\tau_\DM$.
The background is unchanged, and the ratio of response coefficients also gives the ratio of signal count rates.
In the frame rotating at the drive frequency $m_\DM$, the Hamiltonian is $\hat{\mathcal H}_I-\delta\hat\sigma_z/2$, with $\hat{\mathcal H}_I$ as in \cref{eq:DP_RWA}.
The population and parity readouts are invariant under this frame rotation.
Using the complex transverse component defined in \cref{app:population_general}, the equations of motion become
\begin{align}\label{eq:diff_eqns_DM_detuned}
    \dot u&=-(T_2^{-1}+i\delta)u-2\eta z , \nonumber \\
    \dot z&=-(z-\zeq)/T_1+2\eta\operatorname{Re}u .
\end{align}
For uncorrelated qubits initially in the ground state, the response through $\mathcal O(\eta^2)$ therefore follows from the resonant coefficient in \cref{eq:population_response_integral} by replacing the transverse decay rate $T_2^{-1}$ with $T_2^{-1}+i\delta$ and taking the real part:
\begin{align}\label{eq:population_detuned_response}
    \mathcal S(t,\delta)&=
    \operatorname{Re}\!\left[
        \left.\mathcal S(t,0)\right|_{T_2^{-1}\to T_2^{-1}+i\delta}
    \right] .
\end{align}
This expression applies in both thermal limits and at intermediate $\zeq$, retaining arbitrary $\delta t$ within the rotating wave approximation.
For $t\ll\min(T_1,T_2)$, the ratio $\mathcal S(t,\delta)/\mathcal S(t,0)$ reduces to $\operatorname{sinc}^2(\delta t/2)$, with ${\operatorname{sinc}x=\sin x/x}$ and a half-width at half-maximum ${\abs{\delta}_{1/2}\simeq2.78/t}$.
For ${T_2\ll\min(t,T_1)}$, transverse relaxation instead gives the Lorentzian $1/(1+\delta^2T_2^2)$, with ${\abs{\delta}_{1/2}=1/T_2}$.
When ${T_1\gg T_2}$, both uncorrelated optima in \cref{app:population_high,app:population_low} lie beyond $T_2$, so this Lorentzian width applies at $t=\tau$ provided that $\tau_\DM\gg T_2$.
For comparable $T_1$ and $T_2$, the full finite-time profile in \cref{eq:population_detuned_response} has the same width to within a factor of order unity.
If $\tau_\DM\ll T_2$, then $\tau=\tau_\DM$ and the coherent profile applies.
Together these limits give $\abs{\delta}_{1/2}=\mathcal O(1/t_d)$, with $t_d=\min(T_2,\tau_\DM)$, for either thermal regime.

For the GHZ protocol, transverse precession adds a factor $e^{-i\delta s}$ to the integrand in \cref{eq:entangled_response_kernel}, corresponding to the same replacement $T_2^{-1}\to T_2^{-1}+i\delta$ as for uncorrelated qubits.
This gives
\begin{align}\label{eq:entangled_detuned_kernel}
    K(t,\delta)&=\frac{e^{-t/T_1}-e^{-(T_2^{-1}+i\delta)t}}{\delta_\Gamma+i\delta} .
\end{align}
Its resonant limit is ${K(t,0)=K(t)}$.
At fixed $\alpha$, the factor ${K^2(t)\sin^2\alpha}$ in \cref{eq:entangled_response_pairs} becomes $[\operatorname{Im}(e^{-i\alpha}K(t,\delta))]^2$.
Averaging over the uniformly distributed phase gives the signal rate ratio for the leading $n_q^2$ contribution,
\begin{align}\label{eq:entangled_detuned_response}
    \frac{\overline{\mathcal S}_\GHZ(t,\delta)}
        {\overline{\mathcal S}_\GHZ(t,0)}
    &\simeq\frac{\abs{K(t,\delta)}^2}{K^2(t)} .
\end{align}
For ${t\ll T_1}$, this has the same sinc and Lorentzian limits for ${t\ll T_2}$ and ${T_2\ll t}$, respectively.
The GHZ sensing time $\tau$ is of order $\min(T_1/n_q,T_2,\tau_\DM)$, so the response is coherent when $T_1/n_q$ or $\tau_\DM$ is much shorter than $T_2$.
When dephasing sets the sensing time, ${\tau=\mathcal O(T_2)}$ and the full kernel gives a width of order $1/T_2$.
The optimal GHZ bandwidth is therefore ${\abs{\delta}_{1/2}=\mathcal O(1/t_{d,\GHZ})}$, with ${t_{d,\GHZ}=\min(T_1/n_q,T_2,\tau_\DM)}$.

\section{\label{app:log_area}Optimization of experiments to dark photon sensitivity}

\begin{figure*}[ttt]
    \centering 
    \includegraphics[width=\linewidth,trim=0 0.12cm 0.2cm 0, clip=true]{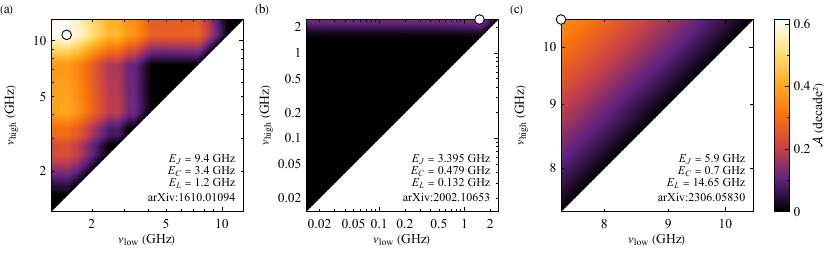}
    \caption{\label{fig:optimization}
    Optimization of the sensitivity of a fluxonium qubit to the search for dark matter using no cavity suppression or enhancement (${\kappa = 1}$), which requires covering a large area in (kinetic mixing $\epsilon$) $\times$ (dark photon mass) defined in \cref{eq:area} beyond what has already been achieved, which is shown in gray in \cref{fig:wide_limits}(a),(b).
    The optimal choice of frequency range is shown with a white dot.
    The parameters are given for each device.}
\end{figure*}

This appendix details the discovery area $\mathcal{A}$ defined in \cref{eq:area}: its motivation, its dependence on exposure and enclosure, its optimization for representative devices, and the comparison with published searches.

For QCD axions, a dark matter candidate sharing a similar mass range as dark photons, the sensitivity of current and past experiments, as well as future projections, is determined by how much it covers parameter space suggested by two models, KSVZ and DFSZ~\cite{Adams:2022pbo}.
In the mass and coupling constant parameter space analogous to the one studied here, this means that experiments covering narrow frequency, but deep coupling sensitivity, are encouraged.
However, for dark photons no such clear goal exists.
Some theory models show a mass range preference, e.g. using Starobinsky inflation~\cite{Kasamaki:2026pri}, but the search remains wide opened.
A metric that weights all masses equally on a logarithmic scale, such as $\mathcal{A}$, therefore suits dark photon searches.

Compared to Refs.~\cite{Chaudhuri:2018rqn, Chaudhuri:2019ntz}, our metric uses a base-10 logarithm instead of natural logarithm on both axes, which results in an overall factor that leaves the comparison unchanged.
The smallest coupling $\epsilon$ we consider comes from a signal-to-noise ratio of five, while they use one.
These works treat the integral of $\log_{10}\epsilon_\text{lim}(x)$ as a constant and drop it, which is reasonable when comparing devices on a same frequency band.
However, because we compare across different frequency bands, we must keep this term.
They also optimize how the total time is distributed over frequency, and find that every e-fold of frequency should receive the same time.
We instead spend the same time $\Tbin$ in every bin.
The two choices agree only when the number of bins per e-fold, $\pi \nu t_d$, is the same at all frequencies, as for $t_d = \tau_\DM$.

\subsection{Existing fluxonium devices}

Choosing a benchmark live time of 1~year, we compare the expected sensitivity of 100~fluxonium qubits to previous generations of experiments (we scale the area $\mathcal{A}$ of these experiments to 1~year in order to be comparable, and in doing so, we assume that their search is background-limited).\footnote{Here, we use the conservative estimate that both light and dark gray have already been ruled out to define the metric, evaluate fluxonium architectures, and compare to haloscope architectures, even though we find that the ranking of devices is relatively insensitive to this choice.}
For simplicity, we assume the device is run over a continuous range of external flux between the minimum and maximum resonance frequencies, even if some intermediate range(s) is already covered by previous experiments.
This metric can easily be rescaled for a different choice of total live time $\mathcal{T}$ or number of qubits $n_q$.
Using $\Nsig/\sigma_0 \propto \epsilon^2 \sqrt{n_q \mathcal{T}}$, the lower limit of the area moves due to a change $(n_q, \mathcal{T}) \to (n_q', \mathcal{T}')$ by $\delta\epsilon = 1/4 \log_{10}(n_q' \mathcal{T}'/[n_q \mathcal{T}])$, and the total area changes by $\Delta \mathcal{A} \simeq \delta\epsilon \Delta x$.
Instead of a number of qubits $n_q$, this can also be used for an experiment that runs with multiple cavities, as planned for ADMX~\cite{Yang:2020xsc}.

We note that this metric is virtually independent of the choice of a cylindrical cavity size as long as $m_\DM \gtrsim 1/R$.
The resonant frequencies of the cavity, due to their narrow dips as shown in \cref{fig:wide_limits}(a), contribute negligibly to the metric.
To better compare across types of cavities, to determine $\mathcal{A}$ for over 200 fluxonium qubit designs, we impose $\kappa = 1$.

\Cref{fig:optimization} shows the sensitivity optimization of three fluxonium qubits through the area $\mathcal{A}$, for the choice of $n_q = 100$~uncorrelated qubits.
The optimal sensitivity for each device corresponds to the location of the white circle.
Values of $\mathcal{A}$ we obtain for the devices we have tested range between $0$ for device that do not have a discovery potential, often due to their frequency range being tuned to an already well-excluded region, and $0.6$.
Panel (a) presents the device from the database with the largest overall area~\cite{Kou:2016spm}, a light fluxonium whose optimal sensitivity is shown in \cref{fig:wide_limits}(a).
Panel (b) presents a heavy fluxonium device which spans more than two orders of magnitude in frequency~\cite{Zhang:2020nrk}, with potential to set the strongest terrestrial limits on $\mathcal{O}(20\text{--}30)$~MHz dark photons, as shown in \cref{fig:wide_limits}(b).
We find that heavy fluxonium devices have very limited discovery potential; despite their large $T_1$, their $T_2$ is relatively similar to lighter fluxonium devices, frequencies below $\sim \SI{1.5}{\giga\hertz}$ are well-covered by previous generations of experiments, and their matrix element $\mel{1}{\hat{n}}{0}$ is highly suppressed because the transition requires tunneling between neighboring wells.
Panel (c) presents a fluxonium-like device called kinemon with a narrower frequency range than typical light fluxonium qubits~\cite{Kalacheva:2023nye}.

The metric is sensitive to the area $\mathcal{A}$ covered by past generations of experiments, which can be seen by the smoothness of panel (c), as it considers the enhanced sensitivity over an approximately smooth background, while panels (a) presents sharp transition features due to the large number of narrow and deep experiments between $\sim 1.5$ and \SI{10}{\giga\hertz}.
Furthermore, due to the smooth background in the frequency covered by the device in panel (c), the optimal range corresponds to the top left corner, indicative of using the full range of external flux.

\subsection{Other existing dark photon experiments}

This metric can be compared with the area $\mathcal{A}$ of previous experiments in the parameter space shown in \cref{fig:wide_limits}(a),(b).
Our baseline for comparison is for each experiment to be compared to everything published before it, by publication year (same year publications are not used for each other's baseline).
Earlier experiments benefit from a smaller background.
To compare with our one-year projections, we rescale each search whose total measurement time $\mathcal{T}$ is published to one year, assuming background-limited searches, ${\epsilon_c \propto \Tbin^{-1/4}}$.
For instance, the MADMAX experiment covered the frequency range \SIrange{19.0}{20.3}{\giga\hertz} in \SI{11.7}{\day}~\cite{MADMAX:2024jnp}, with ${\mathcal{A} \simeq 0.059}$, which would become ${\mathcal{A} \simeq 0.070}$ in one year.
SQMS ran at a frequency of \SI{1.30}{\giga\hertz} for \SI{1000}{\second}~\cite{Cervantes:2022gtv}; its single resonance lies five decades below the earlier limits, but is only ${6.5 \times 10^{-7}}$ decade wide, so ${\mathcal{A} \simeq 3\times 10^{-6}}$, or ${4 \times 10^{-6}}$ in one year.
Meanwhile, GigaBREAD-0 covered in \SI{24}{\day} the new band \SIrange{10.69}{12.47}{\giga\hertz}~\cite{BREAD:2023xhc}, which rescaled to a full year of operations, would give ${\mathcal{A} \simeq 0.18}$.
At lower frequency, multiple runs of the ADMX experiments have strongly constrained the $\mathcal{O}(1)$~GHz regime; the cumulative ADMX 1996--2009~\cite{ADMX:2009iij}, ADMX 2018~\cite{ADMX:2018gho}, ADMX 2019~\cite{ADMX:2019uok} have areas of $\mathcal{A} \simeq 2.0, 0.014, 0.033$ for one year of operation, respectively.
For these, the live running time is not provided, and we assume 13.8~years, 91.4~days, and 273~days, respectively.

At equal one-year exposure, only four published searches cover more new parameter space than 100 qubits of our best fluxonium device, which reach ${\mathcal{A}\simeq0.61}$ at \SIrange{1.5}{11}{\giga\hertz}: ADMX 1996--2009 ($\mathcal{A} \simeq 2.0$), WISPDMX ($1.9$), the Parker Solar Probe ($1.7$), and the Dark E-field Radio pilot ($1.1$). All four lie below \SI{1}{\giga\hertz}, and the first three were the first searches in their frequency range.
We find that every haloscope experiment since 2016 and every search above \SI{1}{\giga\hertz} covers less discovery area than our fluxonium device.

\subsection{Customized fluxonium designs}

Beyond existing devices, one can also investigate the potential of customizing fluxonium qubits for the purpose of a dark photon search.
Specifying typically achieved circuit parameters, we can scan these values in search of a device with optimal sensitivity to dark photons.
We use log space ranges of $E_J/h \in [1.0, 30]~\si{\giga\hertz}$ for the Josephson energy, $E_C/h \in [0.05, 10]~\si{\giga\hertz}$ for the capacitor charging energy, and $E_L/h \in [0.05, 5.0]~\si{\giga\hertz}$ for the inductive energy~\cite{Weissler:2024sqo, FluxoniumGithub, fluxoniumdb}.
We evaluate $\mathcal{O}(7000)$ potential devices, optimizing for each the area allowed by the external flux tuning.
We find that $\mathcal{A}$ typically gets larger with the increase of each of the circuit parameters and thus that the upper edge of our search space, $\lbrace E_J, E_C, E_L \rbrace/h = \lbrace 30, 10, 5.0 \rbrace~\si{\giga\hertz}$, which would result in a device scanning the frequency range $[4.3, 42]~\si{\giga\hertz}$.
Since the upper limit lies far above existing fluxonium devices, we cannot judge whether the dominant noise channels we used to describe $T_1$ and $T_2$, as well as their parameters $A_L/\Phi_0$ and $Q$, would accurately represent such device.
Narrowing the optimization to frequencies below the gigahertz scale, we find that $\mathcal{A} \simeq 0.04$ is possible for the band $\SIrange{20}{30}{\mega\hertz}$ with $\lbrace E_J, E_C, E_L \rbrace/h = \lbrace 1, 0.06, 0.3 \rbrace~\si{\giga\hertz}$, and $\mathcal{A} \simeq 0.05$ for $\SIrange{335}{450}{\mega\hertz}$ with $\lbrace E_J, E_C, E_L \rbrace/h = \lbrace 1, 0.05, 0.9 \rbrace~\si{\giga\hertz}$, both at the lower edge of the Josephson energy range.
In comparison, the heavy fluxonium device we presented in \cref{fig:optimization}(b) and \cref{fig:wide_limits}(b) did not cover new parameter space ($\mathcal{A} = 0$) for the same choice of 100~uncorrelated qubits operated for a year with a package coefficient $\kappa = 1$.

\bibliography{biblio}

\end{document}